\documentclass[]{aastex701}

\usepackage{amssymb}
\usepackage{amsmath}
\usepackage{subfigure}
\usepackage{multirow}

\newcommand\Rey{\mbox{\textit{Re}}}  
\newcommand\Pran{\mbox{\textit{Pr}}} 

\newcommand\eg{e.g.\ }
\newcommand\ie{i.e.\ }
\newcommand\rms{r.m.s.\ }

\newcommand{\pl}{\left(}
\newcommand{\pr}{\right)}
\newcommand{\n}{\nabla}
\newcommand{\vn}{\boldsymbol{\nabla}}
\newcommand{\vect}[1]{\boldsymbol{#1}}
\newcommand{\vel}{\mathbf{u}}
\newcommand{\B}{\mathbf{B}}

\newcommand{\pd}[2]{\frac{\partial #1}{\partial #2}}
\newcommand{\Tpert}{\Theta}
\newcommand{\Cpert}{\xi}

\newcommand{\asp}{\chi}
\newcommand{\Pt}{\mathcal{P}_T}
\newcommand{\Pc}{\mathcal{P}_C}
\newcommand{\Deta}{\mathcal{D}_{\eta}}
\newcommand{\Dnu}{\mathcal{D}_{\nu}}
\newcommand{\leta}{\ell_{\eta}}
\newcommand{\lu}{\ell_{u}}
\newcommand{\Brms}{\mathcal{B}}
\newcommand{\Urms}{\mathcal{U}}

\newcommand{\Ek}{\mbox{\textit{Ek}}}
\newcommand{\Ra}{\mbox{\textit{Ra}}}
\newcommand{\Ro}{\mbox{\textit{Ro}}}
\newcommand{\Nu}{\mbox{\textit{Nu}}}
\newcommand{\Sc}{\mbox{\textit{Sc}}}
\newcommand{\Le}{\mbox{\textit{Le}}}

\newcommand{\Rrho}{\mbox{\textit{R}}_{\rho}}
\newcommand{\Pm}{\mbox{\textit{Pm}}}
\newcommand{\Rm}{\mbox{\textit{Rm}}}

\newcommand{\addtext}[1]{#1}

\shorttitle{Dynamos driven by thermohaline convection}
\shortauthors{Guervilly \& Sarson}

\begin{document}

\title{Dynamos Driven by Thermohaline Convection: Application to White Dwarfs and Terrestrial Planetary Cores}

\author[orcid=0000-0003-2636-2344,gname='C\'eline',sname='Guervilly']{C\'eline Guervilly}
\affiliation{School of Mathematics, Statistics and Physics, Newcastle University, Newcastle Upon Tyne, NE17RU, UK}
\email[show]{celine.guervilly@newcastle.ac.uk}  

\author[orcid=0000-0001-6774-9372,gname='Graeme',sname='Sarson']{Graeme R. Sarson}
\affiliation{School of Mathematics, Statistics and Physics, Newcastle University, Newcastle Upon Tyne, NE17RU, UK}
\email{graeme.sarson@newcastle.ac.uk} 


\begin{abstract}
Crystallisation of the carbon-oxygen core in cooling white dwarfs can drive compositional convection, offering a plausible mechanism for generating magnetic fields via a dynamo process analogous to those in the metallic cores of terrestrial planets. Throughout most of a white dwarf cooling history, core convection operates in the thermohaline (or fingering) regime. Using self-consistent dynamo simulations, we test the ability of fingering convection to generate magnetic fields across a wide parameter range spanning weak to strong stratification relative to rotation. We find that fingering convection sustains large-scale magnetic fields across all tested regimes, organising into either axial dipoles or multipolar configurations with periodic latitudinal migrations. 
The transition from dipolar to multipolar fields occurs when the kinetic energy exceeds approximately ten percent of the magnetic energy, suggesting that dipolar fields break down for relatively weak inertia even in the rotation-dominated regime. Applying our derived power-law scalings to white dwarfs, we predict core magnetic fields of $0.1-1$ MG.
Fingering-convection dynamos could thus explain weakly magnetised white dwarfs, although they cannot account for highly magnetised stars. For terrestrial planets, we find that, in the stratification-dominated regime, this mechanism could generate weak magnetic fields comparable with Mercury’s observed field. By contrast, for the Earth, our results suggest that a similar dynamo operating in the stably-stratified layer at the top of the liquid core would contribute less than one percent of the geomagnetic field.
\end{abstract}

\keywords{\uat{Astrophysical fluid dynamics}{101} --- \uat{Magnetohydrodynamical simulations}{1966} --- \uat{Stellar magnetic fields}{1610} --- \uat{Stellar interiors}{1606} --- \uat{White dwarf stars}{1799}}

\section{Introduction}

A significant fraction of white dwarf (WD) stars are magnetic, with observed field strengths spanning several orders of magnitude, from weak fields ($<100$ kG) to strong fields ($>1$ MG) \citep{Ferrario2020,Bagnulo2022}. Despite extensive research, the origin of these magnetic fields remains uncertain. One possible explanation invokes phase separation during crystallisation in the cooling WD interior \citep{Isern2017}. As a WD cools, its carbon-oxygen core eventually reaches the crystallisation curve and begins to freeze. Because the composition of the solid phase differs from that of the surrounding fluid, crystallisation induces chemical differentiation. Specifically, the solid is preferentially enriched in oxygen, leaving behind a buoyant, carbon-rich liquid. This compositional gradient drives convection in the fluid layer, transporting light elements upwards and mixing the fluid. This mechanism is analogous to compositional convection in the metallic cores of terrestrial planets, where solidification of an inner core releases elements lighter than the iron-rich liquid \citep{Hirose2021}. In the present-day Earth's core, compositional convection is thought to provide the dominant source of kinetic energy driving the geodynamo \citep{Roberts2013,Landeau2022}. In smaller bodies such as Mercury, compositional convection is also thought to provide the main power source for the dynamo, although the associated chemical differentiation may result from the precipitation of iron ``snow'' rather than from inner core solidification \citep{Dumberry2015}. By analogy with these magnetised planetary bodies, a crystallisation-driven convective dynamo operating in the cooling interiors of WDs provides a plausible scenario for explaining the occurrence of magnetic WDs.

Recent studies have explored this scenario, primarily using one-dimensional stellar evolution models and mixing length theory \citep[\eg][]{Isern2017,Schreiber2021,Ginzburg2022,CastroTapia2024,Fuentes2024,Montgomery2024}. Convection in crystallising WDs is thought to occur in the regime of thermohaline convection (also known as fingering convection) during most of the cooling history of the star \citep{Fuentes2023,CastroTapia2024,CastroTapia2025}. In this configuration, the destabilising compositional gradient coexists with a subadiabatic temperature gradient, resulting in an overall stable density stratification. Nevertheless, buoyancy instabilities can develop because thermal diffusion is sufficiently rapid to erase temperature perturbations before they are able to suppress the destabilising compositional contribution to buoyancy. The resulting flows take the form of vertically elongated plumes or ``fingers'' \citep{Stern1960,Turner1985,Radko2013}, which can substantially enhance the transport of chemical composition \citep{Traxler2011b,Brown2013}. In this regime of low P\'eclet number (\ie when thermal diffusion acts on a timescale shorter than the advection timescale), mixing length theory combined with power law scalings  
\addtext{for magneto-rotating convection}
predicts slow characteristic flow velocities and magnetic fields weaker than $10$ kG \citep[\eg][]{Fuentes2024,Montgomery2024}. However, these estimates rely on the strong assumptions inherent to mixing length theory, such as an assumed dominant force balance and a prescribed description of the convective transport. 
Although fingering convection is intrinsically a low P\'eclet number process at the finger scale, which limits the associated convective velocities, it can nevertheless generate secondary system-size flows of large amplitude \citep{Tassin2024,Gray2026}. It is therefore important to complement these mixing length theory predictions with Direct Numerical Simulations (DNS) based on self-consistent magnetohydrodynamic (MHD) models, which can capture nonlinear interactions and include the effects of rotation and magnetism without imposing a priori assumptions about the dominant dynamics.

In the cores of terrestrial planets, thermally stratified layers may also develop when the heat flux across the core-mantle boundary becomes locally subadiabatic \citep[\eg][]{Labrosse2015,Greenwood2021}. If the thermal stratification is sufficiently strong, a stably stratified layer forms despite the unstable compositional gradient. Such a configuration has been proposed for the uppermost region of the Earth's core and for substantial portions of the cores of Mercury and Ganymede \citep{Hauck2006,Davies2024}. The possibility that fingering convection operates in planetary cores has consequently received increasing attention and has motivated the first three-dimensional (3D) global DNS studies of this regime \citep {Net2012,Bouffard2017,Monville2019,Silva2019,Mather2021,Guervilly2022,Tassin2024,Gray2026}. Even though the stable layer is not expected to be the main host for the geodynamo in the Earth's core (as it occupies a relatively thin region at the top of the core), fingering convection might nonetheless be able to produce its own magnetic field, thereby adding a direct secondary contribution to the observed field. For Mercury, a fingering-convection dynamo could offer an alternative scenario to explain the unusually weak surface magnetic field \citep{Anderson2012}, which cannot be explained by planetary dynamo models driven by 
\addtext{single-component overturning convection (which we will refer to as  ``standard" convection hereafter for simplicity, given its widespread use in the literature)}
\citep{Christensen2006}. The Prandtl number, $\Pran$, defined as the ratio of kinematic viscosity to thermal diffusivity, is a key control parameter in the dynamics of fingering convection \citep{Garaud2018}. Liquid metals in planetary cores have low Prandtl numbers $\Pran\sim10^{-1}$. Although this is significantly larger than typical stellar values, it is within two orders of magnitude of the values expected for the crystallising cores of WDs, where $\Pran\sim10^{-3}$. This similarity motivates the use of related MHD models to investigate fingering convection in both planetary cores and WDs. 

Fingering convection has been extensively studied in a variety of geophysical and astrophysical contexts, including oceanography \citep[\eg][]{Schmitt1994,Kunze2003} and stellar interiors \citep[\eg][]{Ulrich1972,Garaud2021}. Because the primary fingering instability is controlled by diffusive processes, its characteristic length scale is typically much smaller than the size of the system \citep{Stern1960}. Consequently, DNS studies have often employed local two- or three-dimensional Cartesian models \citep[\eg][]{Stern2001,Stellmach2011,Paparella2012,Sengupta2018,Yang2020}. However, in rotating spherical systems, the interaction between rotation and convection can produce significant latitudinal variations in the mixing efficiency \citep{Gastine2023}, generating large-scale circulations such as meridional circulation and zonal (\ie azimuthal and axisymmetric) flows. These global-scale flows cannot be captured by local models. Since such large-scale circulations are likely to play an important role in dynamo action, a global approach is required to capture the full dynamo problem. Additionally, dynamo action cannot generate purely 
\addtext{axisymmetric} magnetic fields in a fluid of homogeneous electrical conductivity and magnetic permeability 
\citep{Cowling1933}, making fully 3D simulations essential.

To date, only a very limited number of studies have investigated dynamo action driven by fingering convection. \cite{Mather2021} found no self-sustained dynamo solutions for moderate convective forcing, whereas \citet{Fan2026} demonstrated that fingering convection can sustain dipolar magnetic fields resembling those of geodynamo models driven by standard convection when the thermal stratification remains weak and the convection is strongly rotationally constrained. The aim of this paper is to extend the exploration of fingering-convection dynamos by surveying the broader parameter space in which the effects of stratification range from weak to strong relative to the rotational effects, with the strongly stratified regime being particularly relevant to the interiors of WDs. We solve the 3D MHD equations in a rotating spherical shell, using a setup identical to the hydrodynamical model of \citet{Guervilly2022,Gray2026}, but with the addition of magnetic fields. Our objectives are to determine the conditions required for self-sustained dynamo action, characterise the morphology and strength of the resulting magnetic fields, and derive scaling laws for the field strength that can be extrapolated to astrophysical objects.

\section{Model}
\label{sec:model}
The model consists of a spherical layer of inner radius $R_i$ and outer radius $R_o$ with aspect ratio $\asp=R_i/R_o=0.6$. We use the Boussinesq approximation for a fluid with constant viscosity $\nu$, magnetic diffusivity $\eta$, thermal diffusivity $\kappa_t$, and compositional diffusivity $\kappa_c$.
\addtext{In the Boussinesq approximation, the depth of the fluid layer must be much smaller than the thermodynamic scale heights 
\citep{Spiegel1960}. This approximation is widely used in models of terrestrial planetary cores, where the density stratification is modest ($\sim 20\%$ density variation across the core) \citep{Braginsky1995}. By contrast, WD cores exhibit significant density stratification and therefore do not formally satisfy the assumptions underlying the Boussinesq approximation for a global core model. Additionally, WD cores are composed of degenerate matter, so their thermodynamic properties differ from an ideal fluid \citep{Shapiro1983}. Nevertheless, since the objective of this work is to investigate dynamo action driven by fingering convection including large-scale flows within the simplest possible global framework, we neglect the effects of compressibility and degenerate equation of states, and adopt a Boussinesq formulation as a first step. A more realistic treatment would require anelastic or fully compressible models, but their greater computational cost would severely restrict the range of parameters that can be explored for an initial investigation (see for example \citet{Brown2022} for a fully compressible treatment of fingering convection). We therefore defer the investigation of compressibility effects to future work.}

Using spherical polar coordinates $(r, \theta, \phi)$, the gravity is $\vect{g}=-g_o(r/R_o)\vect{e}_r$.
The layer rotates about the $z$-axis at the rotation rate $\Omega$. 
The density $\rho$ depends linearly on the temperature $T$ and on the concentration in light elements (which we call the fluid composition) $C$,
\begin{equation}
	\rho =  \rho_m \pl 1- \alpha_t (T-T_m) - \alpha_c(C-C_m) \pr,
\label{eq:state}
\end{equation}
where the subscript $m$ denotes a constant mean value, $\alpha_t$ is the coefficient of thermal expansion and $\alpha_c$ the compositional analogue to $\alpha_t$, with $\alpha_t, \alpha_c>0$. 
The temperature and composition are decomposed into a constant mean value, a static component (denoted by the subscript $s$), which is obtained by solving the diffusion equations in the absence of flow, and a perturbation ($\Tpert$ and $\Cpert$, respectively):
\begin{eqnarray}
	&& T(r, \theta, \phi, t) = T_m+T_s(r) + \Tpert(r, \theta, \phi, t), \\
    && C(r, \theta, \phi, t) = C_m+C_s(r) +\Cpert (r, \theta, \phi, t).    
\end{eqnarray}

The system of governing equations is solved in a dimensionless form, where the unit for length is $D=R_o-R_i$ 
\ie in dimensionless form, $r_i=R_i/D=1.5$ and $r_o=R_o/D=2.5$.
The units are $\tau_{\nu}=D^2/\nu$ for time, $\nu^2/(\alpha_t g_o D^3)$ for temperature, $\nu^2/(\alpha_c g_o D^3)$ for composition,
and $\sqrt{\mu \rho_m} \nu/D$ for magnetic field where $\mu$ is the 
magnetic permeability. The dimensionless governing equations are 
\begin{eqnarray}
    && \pd{\vel}{t} + (\vel \cdot \vn )\vel + \frac{2}{\Ek}\vect{e}_z \times \vel = \nonumber \\
    && ~~ -\vn p + \vn^2 \vel + \pl \Tpert + \Cpert \pr  \frac{r}{r_o} \vect{e}_r + (\nabla \times \B) \times \B,
	\label{eq:NS} \\
    && \vn \cdot \vel =0, \\
    && \pd{\B}{t} = \vn \times (\vel \times \B ) + \frac{1}{\Pm} \vn^2 \B,
    \label{eq:B} \\
    && \vn \cdot \B =0, \\
    && \pd{\Tpert}{t} + \vel \cdot \vn \Tpert  + u_r \frac{\textrm{d} T_s}{\textrm{d}r}  =  \frac{1}{\Pran} \n^2 \Tpert, \label{eq:Tpert}\\
	&& \pd{\Cpert}{t} + \vel \cdot \vn \Cpert + u_r \frac{\textrm{d} C_s}{\textrm{d}r}  =  \frac{1}{\Sc} \n^2 \Cpert, \label{eq:Cpert}
\end{eqnarray}
where all fields are dimensionless from now on unless noted otherwise. $t$ is time, $\vel=(u_r, u_{\theta},u_{\phi})$ the velocity, $p$ the pressure, and
$\B=(B_r, B_{\theta},B_{\phi})$ the magnetic field. 
The dimensionless numbers are the Ekman number $\Ek$, Prandtl number $\Pran$, Schmidt number $\Sc$, and magnetic Prandtl number $\Pm$, 
\begin{eqnarray}
    \Ek=\frac{\nu}{\Omega D^2}, ~~\Pran=\frac{\nu}{\kappa_t}, ~~ \Sc=\frac{\nu}{\kappa_c},
    ~~\Pm=\frac{\nu}{\eta}.
\end{eqnarray}

The strength of the stratification is controlled by the radial gradients of the static fields, which are set to 
\begin{eqnarray}
	\quad \frac{\textrm{d} T_s}{\textrm{d}r} &=&  - \frac{\Ra_t}{\Pran} \frac{r_i}{r^2},
    \label{eq:Ts}
	\\
	\frac{\textrm{d} C_s}{\textrm{d} r} &=& \frac{Ra_c}{\Sc(1-\asp^3)}  \pl \frac{r_i }{r_o^3} r - \frac{r_i}{r^2} \pr,
    \label{eq:Cs}
\end{eqnarray}
where the thermal and compositional Rayleigh numbers are respectively
\begin{equation}
	\Ra_t = - \frac{N_t^2 R_o D^3}{\nu \kappa_t}, \quad \Ra_c = - \frac{N_c^2 R_o D^3}{\nu \kappa_c}.
\end{equation}
$N_t^2$ and $N_c^2$ are the thermal and compositional components of the buoyancy frequency, defined as $N^2 = \vect{g}\cdot \n \pl \rho/\rho_m \pr$. $N^2$ corresponds to the frequency of oscillations of fluid parcels displaced in the vertical direction 
in stably-stratified systems, where $N^2=N_t^2+N_c^2>0$ by definition. $N_t^2$ and $N_c^2$ are measured at the bottom boundary:
\begin{equation}
 	N_t^2 = \alpha_t g_o \asp \frac{\textrm{d} T_s^{\ast}}{\textrm{d}r^{\ast}}, ~~
    N_c^2 = \alpha_c g_o \asp \frac{\textrm{d} C_s^{\ast}}{\textrm{d}r^{\ast}},
\end{equation}
where the asterisk denotes the dimensional fields. 
In fingering convection, where the temperature gradient is stable and the compositional gradient is unstable, $N_t^2>0$ (\ie $\Ra_t<0$) and $N_c^2<0$ ($\Ra_c>0$).
We assume that there are no heat sources within the layer, so the static temperature gradient~\eqref{eq:Ts} ensures that the total outward heat flux at $r=r_o$ equals the total incoming heat flux at $r=r_i$.
Additionally, we assume that the compositional flux is zero $r=r_o$. Consequently, in order to obtain a static steady state, an homogeneous sink in the layer compensates the inflow of light elements at $r=r_i$ (hence the additional term that linearly depends on $r$ in equation~\eqref{eq:Cs}).
\addtext{The model is designed to investigate the statistically steady state of sustained fingering convection over a relatively short evolutionary period, during which the fingering layer depth and buoyancy driving are assumed to remain approximately constant.
An alternative approach would be to start from an initially homogeneous composition and impose a compositional flux at the lower boundary, allowing the fingering layer to gradually develop. While the transient evolution in these two setups would certainly differ, we expect the properties of the sustained convection within the fingering layer to be relatively insensitive to the initial conditions, particularly at low Prandtl numbers \citep[\eg][]{Cresswell2025}. This is in contrast to layered double-diffusive convection, where the long-term evolution can depend sensitively on the initial state \citep[\eg][]{Wong2022}. A direct comparison between the two setups would be valuable and is left for future studies.}

The boundary conditions for the perturbations $\Tpert$ and $\Cpert$ are zero radial fluxes at both boundaries.
For the velocity, we use impenetrable boundary conditions at both boundaries with stress-free condition at $r=r_i$ 
and no-slip condition at $r=r_o$.
For the magnetic field, we assume an electrical insulator at both boundaries.

All the simulations are performed with the open-source code XSHELLS (\url{https://nschaeff.bitbucket.io/xshells/}) \citep{Schaeffer2013,Schaeffer2017}, which has previously been used to run hydrodynamic and magneto-hydrodynamic simulations of double-diffusive convection \citep{Monville2019,Guervilly2022,Gray2026,Pruzina2025}.
XSHELLS is a C++ pseudo-spectral code that solves the governing equations \eqref{eq:NS}-\eqref{eq:Cpert} 
in a 3D spherical geometry. 
As standard, the velocity and magnetic fields are decomposed into poloidal and toroidal components to ensure that $\vel$ and $\B$ are solenoidal. 
In the radial direction, the code uses a second-order finite difference scheme with $N_r$ points.
All the fields are expanded in spherical harmonics $Y_l^m(\theta,\phi)$ of degree $l$ and order $m$, which are truncated at $L_{max}$ and $M_{max}$ respectively. The numerical resolution for the two canonical cases discussed below is $(N_r,L_{max},M_{max})=(256, 324, 324)$ for the rotation-dominated case and $(456, 511, 510)$ for the stratification-dominated case.
A two-fold azimuthal symmetry is imposed for this latest case (\ie only the even spherical harmonics order $m$ are computed in addition to $m=0$), which is our most computationally demanding calculation.

\section{Results}

\subsection{Parameter selection}

\begin{figure}
	\centering
	\subfigure[]{\includegraphics[clip=true,width=0.45\textwidth]{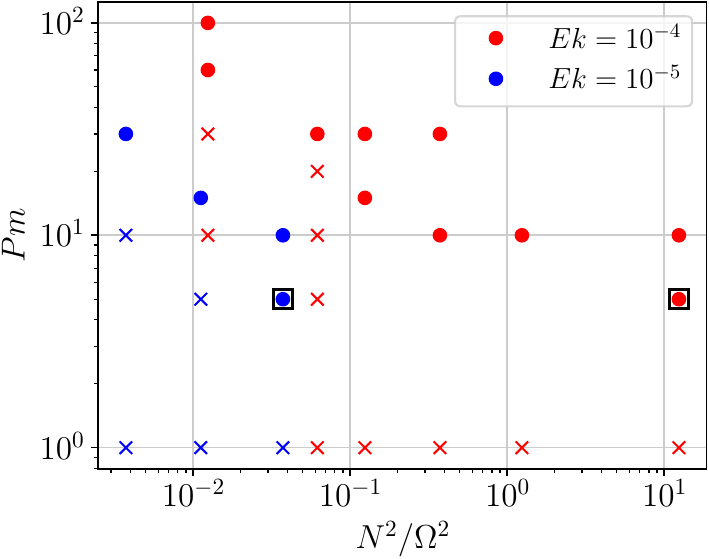}}
    \hspace{0.2cm}
    \subfigure[]{\includegraphics[clip=true,width=0.45\textwidth]{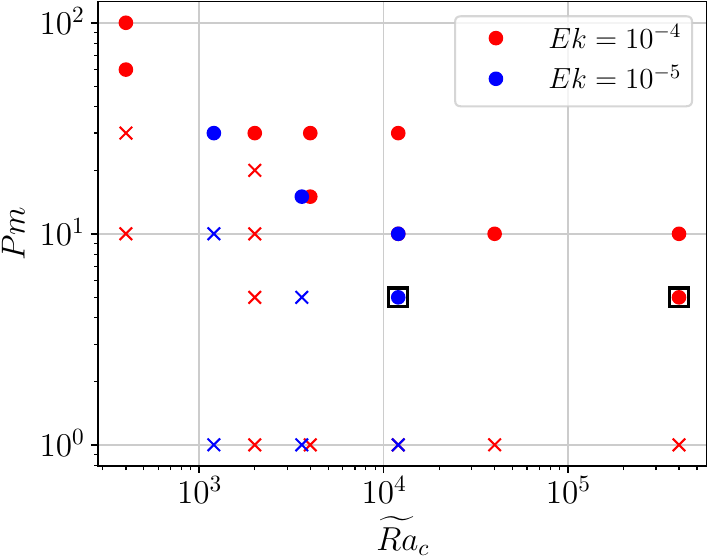}}
	\caption{Location of the simulations in the parameter space $\Pm$ vs (a) the normalised stratification strength $N^2/\Omega^2$ and (b) the reduced compositional Rayleigh number  $\widetilde{\Ra}_c=\Ra_c\Ek$. Crosses correspond to failed dynamos and circles to successful dynamos. The two simulations highlighted by a square symbol are discussed in Sections~\ref{sec:rapid}-\ref{sec:slow}.}
	\label{fig:diag}
\end{figure}

The static gradients~\eqref{eq:Ts} and \eqref{eq:Cs} vary with radius. However, the variations of $N^2$ across the layer are relatively modest with $N^2(r_i)/N^2(r_o)=1.17$ for $\Ra_t=-\Ra_c/3$, which are the parameters that we use throughout this study. The values of the stratification quoted in the text will therefore be measured at the bottom of the domain. To compare the effects of the stratification with the rotational effects, we normalise $N^2$ by $\Omega^2$,
\begin{eqnarray}
 \frac{N^2}{\Omega^2} &=& \Ek^2 \frac{r}{r_o} \left( \left. \frac{\textrm{d}T_s}{\textrm{d}r} \right|_{r=r_i} 
    + \left. \frac{\textrm{d}C_s}{\textrm{d}r} \right|_{r=r_i} \right) \nonumber \\
    &=& - \frac{\Ek^2}{r_o} \left( \frac{\Ra_t}{\Pran}+ \frac{\Ra_c}{\Sc} \right) \nonumber \\
    &=& \frac{\Ek^2}{r_o} \frac{\Ra_c}{\Sc} \left(\Rrho-1\right),
\end{eqnarray}
where we define the density ratio as \mbox{$\Rrho=N_t^2/|N_c^2|=\Le |\Ra_t|/\Ra_c$} at $r=r_i$
and $\Le$ is the Lewis number, $\Le=\kappa_t/\kappa_c=\Sc/\Pran$.
The system is stable to overturning convection when $R_{\rho}>1$ and unstable to fingering convection when $1<R_{\rho}<\Le$ for large Rayleigh numbers \citep{Stern1960,Sengupta2018,Monville2019}.\footnote{Note that fingering convection can also be preferred to overturning convection rolls for $\Rrho<1$ \citep{Kellner2014}.}  
We consider cases corresponding to strong and weak stratification effects compared with the rotational effects, measured by the ratio $N^2/\Omega^2$.
Given the substantial number of independent parameters, we only explore variations of the stratification 
where $\Ra_c$ and $\Ra_t$ are changed by the same factor, \ie the density ratio is kept constant at $\Rrho=\Le/3$.
\addtext{Since the density ratio remains poorly constrained in astrophysical interiors, we adopt this value as it lies approximately midway within the range unstable to fingering convection (for $N^2>0$), as measured by a rescaled density ratio \mbox{$r_{\rho}=(\Rrho-1)/(\Le-1)=0.26$} \citep{Traxler2011b}. Recently, \cite{FrazaoFernandes2026} estimated $\Rrho\approx10$ for the thermohaline region of WDs, implying $r_{\rho}\lesssim 10^{-3}$. The present simulations therefore provide a reference case at moderate $r_{\rho}$; the sensitivity of the results to the density ratio will be investigated in a forthcoming study.}

In the metallic cores of terrestrial planets, $\Le\sim 10^3$ and $\Pran\sim 0.1$ \citep{Olson2015}, while in WDs, $\Le\sim 10^4$ and $\Pran\sim 10^{-3}$ \citep{Schwab2019,Fuentes2024}.
Such disparate values of the diffusion coefficients are not computationally achievable in DNS and we are forced to use values closer to unity. To keep the relevant ordering of the diffusivity coefficients $\kappa_t>\nu>\kappa_c$ under the constraint of computational resources, we fix $\Le=10$ and $\Pran=0.3$ in all our simulations. 

The Ekman number measures the ratio of the viscous diffusion timescale on the system size ($\nu/D^2$) to the rotational timescale ($\Omega^{-1}$). Values of $\Ek$ are very small in planets and stars; typically $\Ek~\sim 10^{-14}-10^{-12}$ for terrestrial planets and $\Ek~\sim 10^{-15}-10^{-9}$ for WDs \addtext{(see estimates and references for $\nu$, $D$ and $\Omega$ given in Table~\ref{tab:Params})}. 
Again such a gap in timescales is not achievable in DNS and much larger values of $\Ek$ must be used.
Here we use $\Ek=\{10^{-5},10^{-4}\}$, which are standard values for computational convection-driven dynamos. Varying $\Ek$ allows us to assess the dependence of the dynamics on $\Ek$, and so, to attempt extrapolation of our results to astrophysical conditions.

For each values of $\Ek$ and $\Ra_c$, we vary $\Pm$ to determine the threshold for dynamo action.
Figure~\ref{fig:diag}(a) represents the simulations in the parameter space $\Pm$ vs $N^2/\Omega^2$.  
We obtain dynamos for all the hydrodynamical regimes considered, between $N^2/\Omega^2=10^{-2}$ and $10$, provided that $\Pm$ is large enough.
By dynamo, we mean growing magnetic energy in a kinematic phase, followed by a subsequent saturated phase where the magnetic energy fluctates around a mean value in a statistically-steady state.
Adequate numerical resolution is crucial for dynamos to ensure that magnetic dissipation is well resolved, especially at high $\Pm$. To check this, the angular grid resolution is set so that the magnetic energy spectrum has a drop of a least 4 decades in its tail (\eg see Figures~\ref{fig:spec_E5Rac3e9Pm5} and \ref{fig:spec_E4Rac1e10Pm5}).
Most simulations are run for at least one magnetic diffusion time $\tau_{\eta}=D^2/\eta=\Pm \tau_{\nu}$ in the saturated phase to ensure that any transient phase has passed. However, since the magnetic Prandtl is greater than unity in all cases, this requires long time integration. Our most demanding case (at $N^2/\Omega^2>10$) was therefore run for $0.8\tau_{\eta}$ above the dynamo onset at $\Pm=5$ (\ie four viscous timescales).

The smallest value of $\Pm$ at which a dynamo operates (\ie the critical $\Pm$, $\Pm_c$) for our selected parameters is $\Pm=5$. 
\addtext{For comparison, WD cores have $\Pm$ close to unity \citep{FrazaoFernandes2026}, whereas liquid metals in planetary cores have much smaller values, of the order of $10^{-6}$. It is therefore important to determine how $\Pm_c$ varies as the Ekman and Rayleigh numbers approach more realistic values.}
Increasing $N^2/\Omega^2$ leads to a decrease of $\Pm_c$ at fixed $\Ek$. For fixed $N^2/\Omega^2$, a decrease in $\Ek$ leads to a decrease of $\Pm_c$, at least in the rotation-dominated regime $N^2/\Omega^2<0.1$ where we have overlapping points at different $\Ek$.  
In dynamos driven by standard convection in rotating shells, the critical $\Pm$ also tends to decrease with the Ekman number, but is typically less than unity for $\Ek<10^{-4}$ \citep{ChristensenAubert06}.
This is perhaps an indication that fingering convection might be less efficient in driving a dynamo than standard convection for parameters readily available to DNS.

The critical compositional Rayleigh number at the onset of rotating fingering convection in the low $\Ra_c$ regime scales as $\Ek^{-1}$ \citep{Monville2019}, in contrast with standard convection, where the critical Rayleigh number scales as $\Ek^{-4/3}$ \citep{Jones2000}.
It is therefore informative to map the dynamo region in the parameter space $\Pm$ vs $\widetilde{\Ra}_c$, where $\widetilde{\Ra}_c=\Ra_c \Ek$ is the reduced Rayleigh number \addtext{(measuring the supercriticality and} following studies of standard convection where the reduced Rayleigh number is defined as $\Ra_c \Ek^{4/3}$ \citep[\eg][]{Sprague2006}). Figure~\ref{fig:diag}(b) shows that the dynamo threshold decreases with increasing $\widetilde{\Ra}_c$ and is insensitive to $\Ek$ for fixed reduced Rayleigh numbers. This suggests that dynamo action might occur at lower $\Pm$ if we were able to increase the convective forcing further. \addtext{This is particularly relevant to astrophysical objects, which have much stronger convective forcing than explored here:  whilst our simulations reach $\widetilde{\Ra}_c=4\times 10^5$, estimates of $\widetilde{\Ra}_c$ exceed $10^{10}$ in planets and $10^{20}$ in WDs (see estimates for $\Ra_c$ in Table~\ref{tab:Params}).}

In the result sections below, we describe in detail two cases with the lowest $\Pm$ in the rotation-dominated and stratification-dominated regimes (identified by a square in Figure~\ref{fig:diag}).

\subsection{Rotation-dominated regime}
\label{sec:rapid}

\begin{figure*}
	\centering
    \includegraphics[clip=true,width=0.95\textwidth]{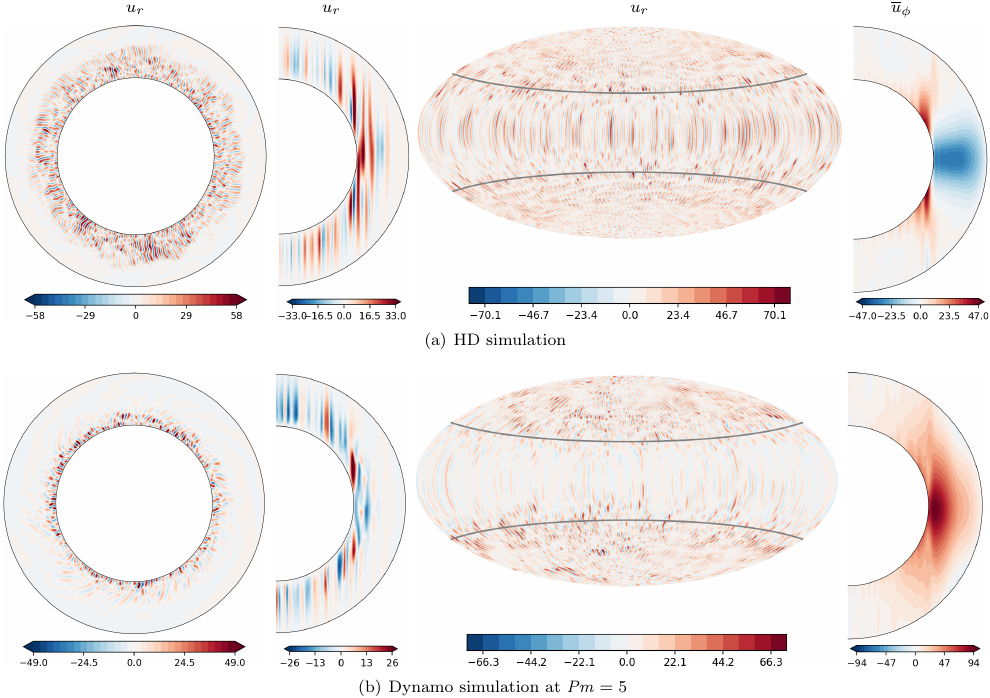}
	\caption{Snapshots of the radial and zonal velocities for $\Ek=10^{-5}$ and $N^2/\Omega^2=0.04$ in (a) the hydrodynamic simulation and (b) the dynamo simulation at $\Pm=5$. From left to right: radial velocity in the equatorial plane, a meridional plane, and in a spherical projection at $r=1.8$, and zonal velocity in the meridional plane \addtext{(the overbar denotes an azimuthal average)}. The gray lines on the spherical projection corresponds to the intersection of that surface with tangent cylinder, delimiting polar and equatorial regions.}
	\label{fig:E5Rac3e9_U}
\end{figure*}

We first consider the rotation-dominated (or weakly-stratified) regime where $N^2/\Omega^2<1$. 
We focus on the case $\Ek=10^{-5}$ and $\Ra_c=1.2\times 10^9$ ($\Ra_t=-4\times 10^{8}$), corresponding to  $N^2/\Omega^2=0.04$. 
Figure~\ref{fig:E5Rac3e9_U}(a) shows snapshots of the radial and zonal velocities in the hydrodynamic (HD) simulation. 
For these parameters, fingering convection occurs both outside and inside the tangent cylinder (the virtual cylinder tangent to the inner boundary and aligned with $z$). For rapid rotation, fingering convection takes the form of columnar flows that are aligned with the rotation axis. The columnar fingers are elongated in the radial direction and narrow in the azimuthal (transverse) direction. 
\addtext{The transverse finger width decreases with the strength of the thermal stratification, consistent with the theoretical Stern lengthscale, which corresponds to the fastest growing linear modes and scales as $|\Ra_t|^{-1/4}$ \citep{Stern1960}. Previous HD studies have shown that the finger width approximately follows the Stern scale in the nonlinear regime, both with and without rotation \citep[\eg][]{Sengupta2018,Guervilly2022,Tassin2024,Rosenthal2025}.}

\begin{figure*}
	\centering
	\includegraphics[clip=true,height=6.5cm]{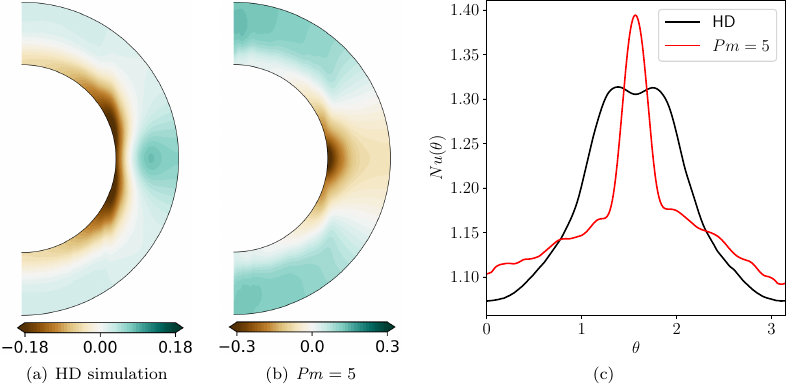}
	\caption{(a)-(b) Snapshots of the axisymmetric composition perturbation in a meridional cross-section for $\Ek=10^{-5}$ and $N^2/\Omega^2=0.04$. The composition is normalised by the basic state composition $C_s$ at $r=r_i$.
    (c) Compositional Nusselt number as a function of the co-latitude $\theta$.}
	\label{fig:E5Rac3e9Pm5_Caxi}
\end{figure*}

In this columnar regime, non-magnetic fingering convection is most efficient at transporting composition and temperature \addtext{(radially)} in the equatorial region.
\addtext{This is similar to the latitudinal regionalisation of mixing efficiency observed in standard rotating convection for small supercriticality  \citep{Gastine2023}.}
\addtext{Thus the upper part of the equatorial region contains relatively colder, light-element enriched fluid; whilst at mid-latitudes, close to the tangent cylinder, there is relatively warmer, light-element depleted fluid.
The thermal and compositional perturbations oppose each other in the buoyancy anomaly. However, at large Lewis numbers, the more efficient smoothing of the latitudinal temperature gradients by diffusion results in relatively stronger latitudinal gradients of the composition.}
These create baroclinic zonal flows in a thermo-compositional wind balance with a retrograde zonal flow in the equatorial region and a ring of prograde zonal flow around the tangent cylinder \citep{Guervilly2022} (Figure~\ref{fig:E5Rac3e9_U}(a)). The zonal velocity is of smaller amplitude than the typical non-axisymmetric velocity in this case. The typical dimensionless velocity is quantified by a Reynolds number, $\Rey=\Urms^{\ast} D/\nu$, where the root mean square (r.m.s.) velocity $\Urms^{\ast}$ is calculated from the time and volume average of the kinetic energy in the saturated phase\footnote{\addtext{As before,} the asterisk denotes dimensional quantities.}. 
We differentiate between the non-axisymmetric velocity (\ie the modes with order $m>0$ in the spherical harmonics decomposition), denoted $\Rey$, and the zonal velocity (\ie toroidal $m=0$ mode), denoted $\Rey_0$. In the HD case, $\Rey=16.1$ and $\Rey_0=12.8$.  

\begin{figure*}
	\centering
	\includegraphics[clip=true,width=0.75\textwidth]{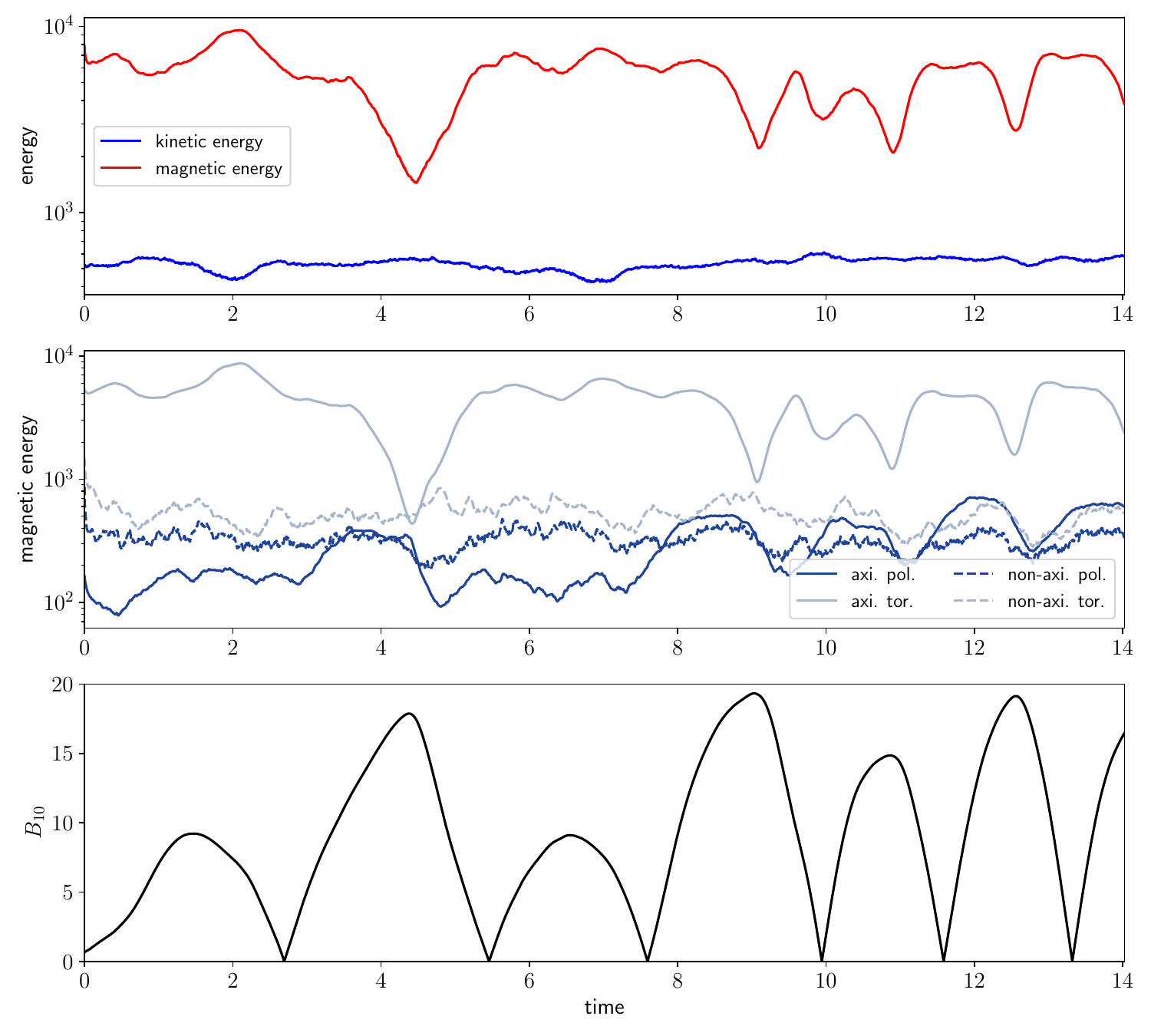}
	\caption{Time series of the kinetic and magnetic energies and the amplitude of the axial dipole component at $r=r_o$ ($B_{10}$) for $\Ek=10^{-5}$, $N^2/\Omega^2=0.04$ and $\Pm=5$. The simulation has been run for nearly three magnetic diffusion timescales ($\tau_{\eta}=D^2/\eta=\Pm \tau_{\nu}$) in the saturated phase of the dynamo.}
	\label{fig:Energies_E5Rac3e9Pm5}
\end{figure*}

This columnar flow produces a dynamo for $\Pm\geq5$.
Figure~\ref{fig:Energies_E5Rac3e9Pm5} shows the time series of the kinetic and magnetic energies in the saturated phase for $\Pm=5$. The dynamo saturates with a magnetic energy that is approximately 10 times greater than the kinetic energy. The dominant component of the magnetic field is the toroidal axisymmetric field. The poloidal and toroidal axisymmetric fields undergo large fluctuations compared to their mean values, by contrast to the non-axisymmetric components, which have a smaller standard deviation. The time series of the amplitude of the axial dipole component ($(l,m)=(1,0)$) at the top boundary, $B_{10}$, also shown in Figure~\ref{fig:Energies_E5Rac3e9Pm5}, indicates that this fluctating behaviour is quasi-periodic for the axial dipole.  

\begin{figure}
	\centering
	\subfigure[]{\includegraphics[clip=true,width=0.49\textwidth]{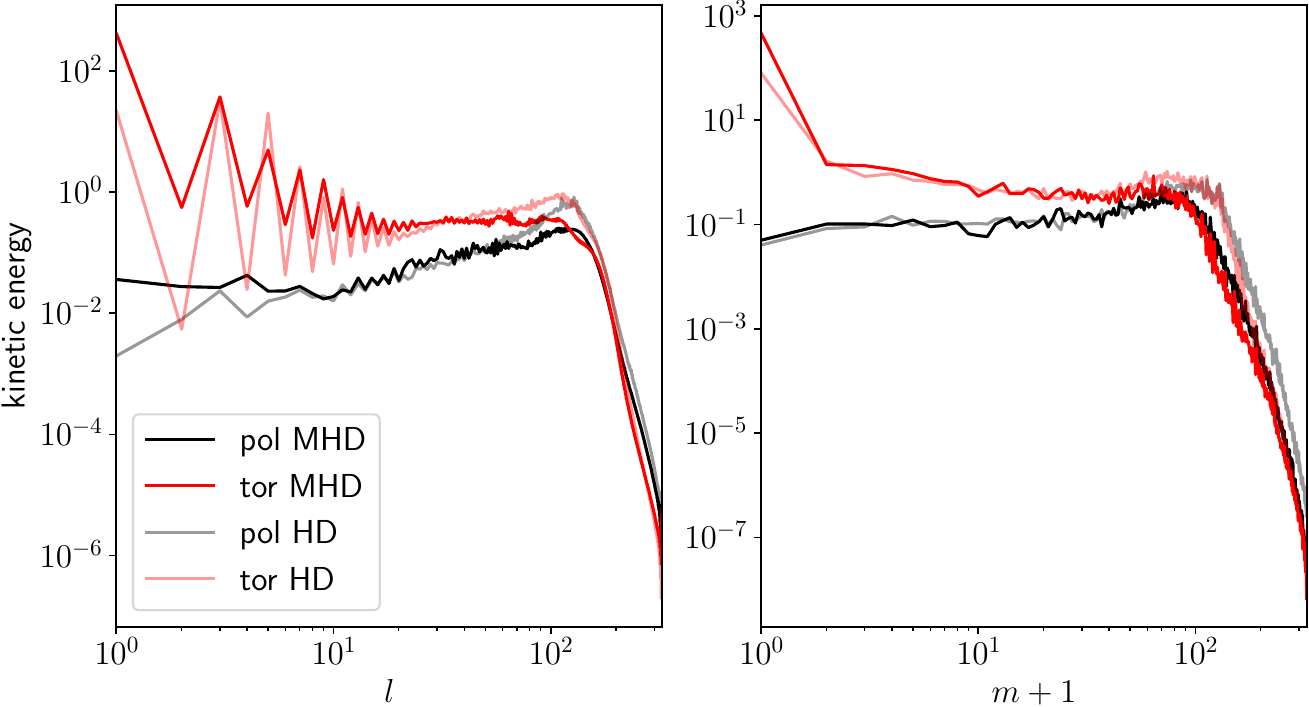}}
    \subfigure[]{\includegraphics[clip=true,width=0.49\textwidth]{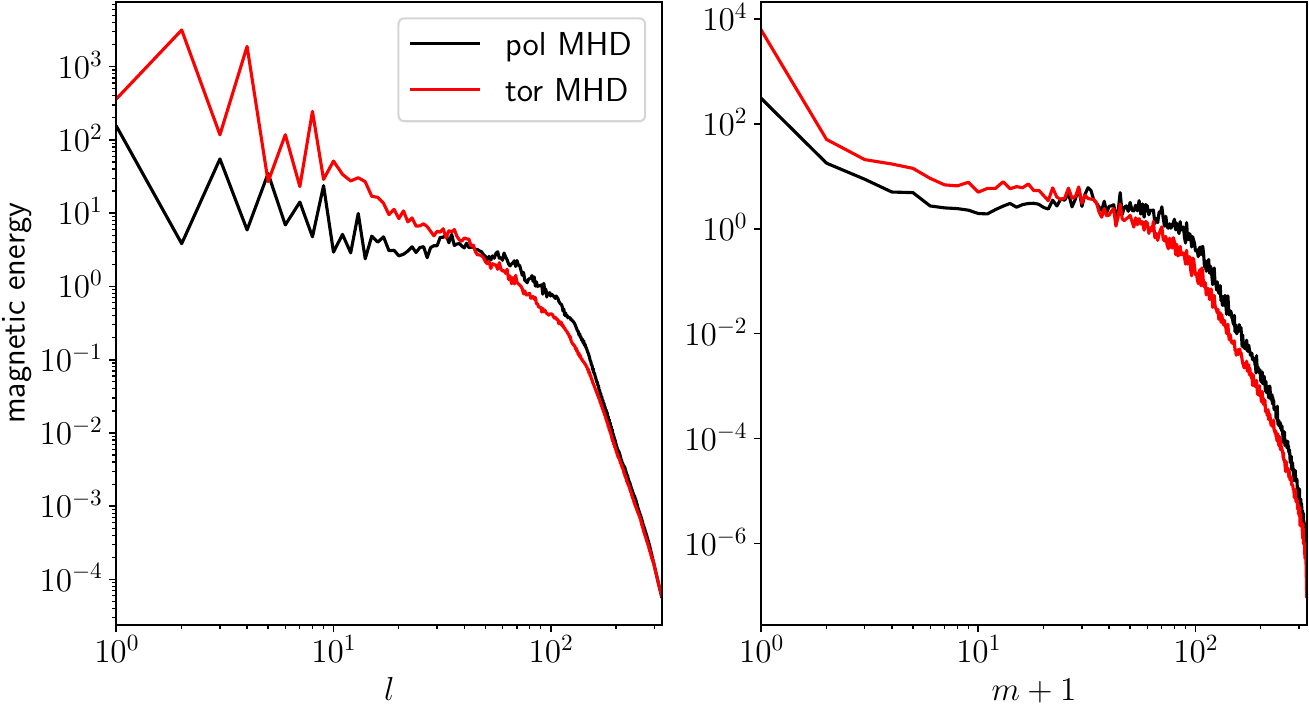}}
	\caption{Power spectra of the kinetic and magnetic energy separated into poloidal and toroidal components as a function of the spherical harmonics degree $l$ and order $m$ for $\Ek=10^{-5}$, $N^2/\Omega^2=0.04$ and $\Pm=5$. 
    \addtext{The power spectra of the kinetic energy in the HD simulation are also shown in (a) for comparison.}
    The spectra are averaged in radius excluding the boundary layers. The spectra are taken from a snapshot, but are representative of the fields at different times.}
	\label{fig:spec_E5Rac3e9Pm5}
\end{figure}

Figure~\ref{fig:spec_E5Rac3e9Pm5} shows the power spectra of the kinetic and magnetic energies as a function of the spherical harmonics degree $l$ and order $m$ at a given time. This is extracted from a snapshot, but is representative of the magnetic field and velocity at different times. The poloidal magnetic field is dominated by the dipole ($l=1$) then followed by the octupole ($l=3$) and is largely axisymmetric ($m=0$). 
The periodic fluctuations of $B_{10}$ in Figure~\ref{fig:Energies_E5Rac3e9Pm5} shows that the axial dipole periodically collapses (and then a higher odd degree, such as an octupole, takes over), but this only happens close to the top boundary. Inside the layer, the axial dipole always dominates. 
This is therefore a large-scale dynamo with a clear scale separation between the coherent, system-size magnetic field and the small-scale flow (with the transverse finger width corresponding to $l\approx 100$ and $m\approx100$ as seen on the kinetic energy spectra). 
The field produced at the finger width is significantly smaller than the large-scale field. 

\begin{figure*}
	\centering
	\includegraphics[clip=true,width=0.8\textwidth]{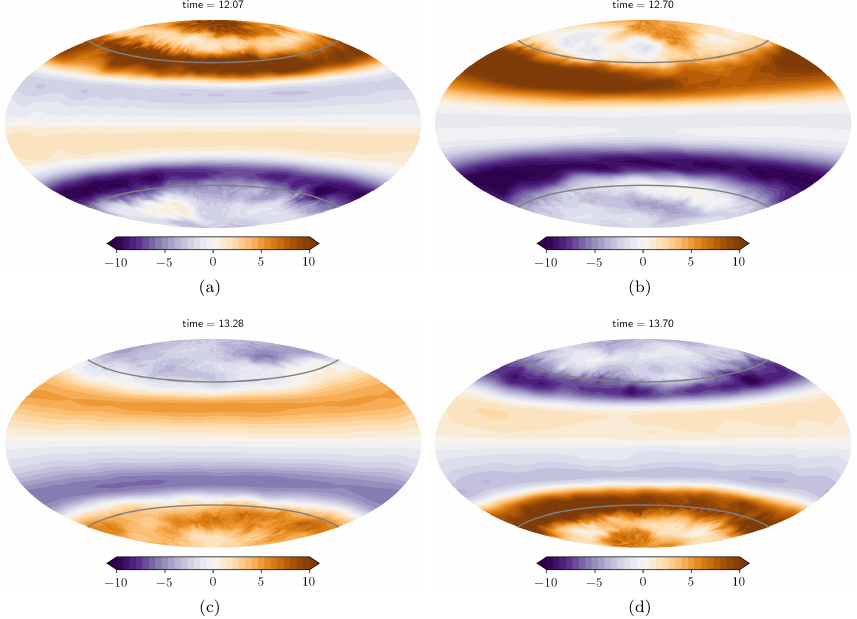}
	\caption{Snapshots of the radial magnetic field on a surface projection at $r=r_o$ taken over half a period for $\Ek=10^{-5}$, $N^2/\Omega^2=0.04$ and $\Pm=5$.}
	\label{fig:E5Rac3e9Pm5_Brsurf}
\end{figure*}

\begin{figure*}
	\centering
	\includegraphics[clip=true,width=0.7\textwidth]{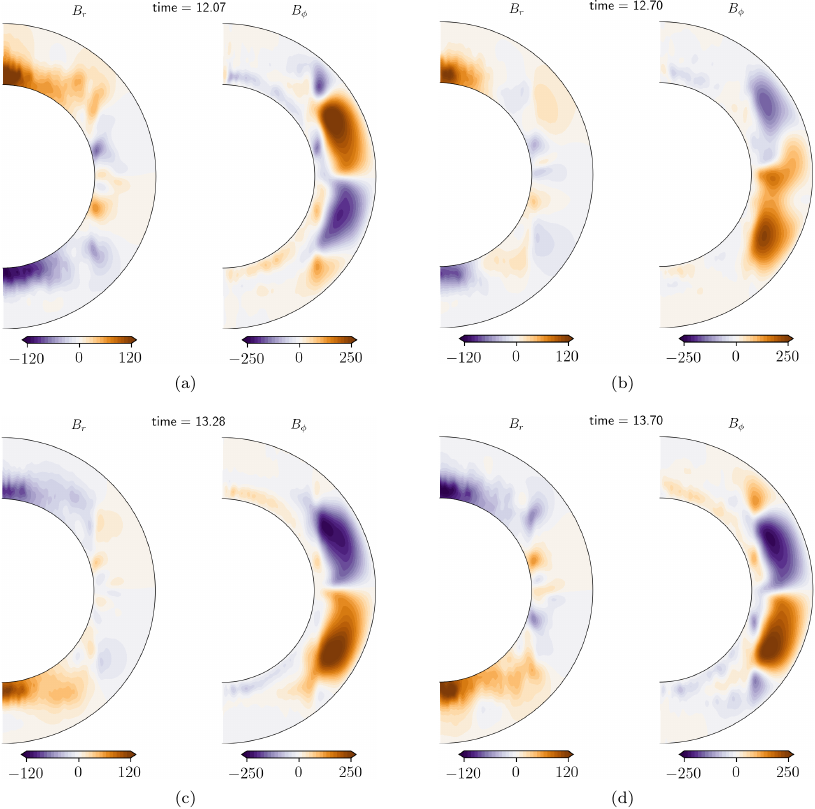}
	\caption{Same as Figure~\ref{fig:E5Rac3e9Pm5_Brsurf} for the radial and azimuthal components of the axisymmetric magnetic field in a meridional plane.}
	\label{fig:E5Rac3e9Pm5_Baxi}
\end{figure*}

Snapshots of the radial and axisymmetric magnetic field are shown in Figures~\ref{fig:E5Rac3e9Pm5_Brsurf} and \ref{fig:E5Rac3e9Pm5_Baxi} for selected times over half a period of the quasi-periodic pattern observed in the time series of the magnetic energy.  At the top boundary, the radial magnetic field is mainly an axial dipole with the strongest values close to the tangent cylinder. The periodic cycle corresponds to a sign reversal of the axisymmetric field with a full cycle taking approximately one magnetic diffusion timescale to complete. A reversal corresponds to the displacement of axisymmetric toroidal and poloidal magnetic patches towards the equator outside the tangent cylinder and towards the poles inside the tangent cylinder. As the patches travel latitudinally, they are progressively replaced by patches of the opposite sign that nucleate close to the tangent cylinder. The quasi-periodicity of the magnetic energy is also observed at higher $\Pm$, but the pattern becomes less regular. Cyclic, solar-like dynamo waves of this type have also been observed in dynamo simulations driven by standard convection \citep[\eg][]{Goudard2008}. 

The presence of the magnetic field visibly modifies the flow. The radial and azimuthal velocities are shown on Figure~\ref{fig:E5Rac3e9_U}(b) for comparison with the HD simulation. 
The \addtext{\rms value} 
of the non-axisymmetric flow decreases sightly ($\Rey=13.6$ for $\Pm=5$).
The decrease of the radial flow is particularly visible in the equatorial region, where the toroidal magnetic field is strongest.
\addtext{The comparison of the power spectra of the kinetic energy in the HD and dynamo simulations (Figure~\ref{fig:spec_E5Rac3e9Pm5}) shows that the spectral peak of the poloidal energy (corresponding to the dominant transverse finger width) is unchanged in the $l$-spectrum, but undergoes a small shift towards smaller azimuthal order $m$ in the dynamo simulation.}
\addtext{Figure~\ref{fig:E5Rac3e9_U}(b) shows that }the zonal flow has reversed direction from retrograde to prograde in the equatorial region. The reversal of the zonal flow direction is accompanied by an increase in its amplitude, with a \rms value that more than double in the presence of the magnetic field ($\Rey_0=29.6$ for $\Pm=5$) and is now greater than the \rms radial velocity.
This reversal of the zonal flows is accompanied by a reversal of the latitudinal gradient of the composition perturbation (Figure~\ref{fig:E5Rac3e9Pm5_Caxi}(b)) with light-element enriched upper polar regions and depleted lower equatorial regions.

To assess how the magnetic field affects the convective transport in polar and equatorial regions, we measure a compositional Nusselt number, which is the ratio of the total compositional flux to the conductive flux. Since the model has fixed-flux boundary conditions, we use the composition difference across the layer to estimate the total compositional flux \citep{Mound2017,Monville2019}. Here we define a local measure of the Nusselt number as a function the co-latitude $\theta$,
\begin{equation}
    \Nu_c (\theta)= \frac{C_s(r_o) - C_s(r_i)}{\overline{C}(r_o,\theta) - \overline{C}(r_i,\theta)},
\end{equation}
where the overbar denotes an azimuthal average. Figure~\ref{fig:E5Rac3e9Pm5_Caxi}(c) shows the latitudinal profile of $\Nu_c$ in the HD simulation and for $\Pm=5$. $\Nu_c$ is slightly larger in the polar regions in the dynamo simulation compared with the HD case, whilst it is largely reduced at mid-latitudes. The peak in the equatorial region takes a higher value in the dynamo simulation, but is much narrower. The reduction of the mixing efficiency at mid-latitudes leads to the reversal of the latitudinal compositional gradient outside the tangent cylinder, which in turn, leads to a reversal of vertical gradient of the zonal flow according to the thermo-compositional wind balance, hence the change in the zonal flow direction from retrograde to prograde in that region. The intensification of the radial shear from the zonal flow in the equatorial region disrupts the columnar fingers outside the tangent cylinder. In addition to a smaller flow amplitude, the fingers now also have a much shorter radial extent than in the HD case (Figure~\ref{fig:E5Rac3e9_U}(b)). Given the non-linear nature of the dynamics, it is unclear if the disruption of the radial flows in the equatorial region is solely attributable to the zonal flow or if the presence of the strong toroidal field in the region also plays a role.  

The feedback of the magnetic field on the zonal flows and fingering convection and the quasi-periodic behaviour are also observed at $\Ek=10^{-4}$ for $N^2/\Omega^2<1$. In a case where fingering convection was not initially present inside the tangent cylinder for small Rayleigh numbers, convection is triggered by the presence of the poloidal magnetic field in the polar regions. 
This is consistent with the local increase of $\Nu_c$ observed near the poles in the dynamo simulation on Figure~\ref{fig:E5Rac3e9Pm5_Caxi}(c).
\addtext{The enhancement of convective transport in the polar regions in the presence of the magnetic field is associated with a small local increase in radial velocity, while the decrease at mid-latitudes is similarly associated with a local reduction in radial velocity. Overall, these local variations lead to a small reduction in the \rms non-axisymmetric velocity averaged over the whole sphere, as noted earlier.}
The increased efficiency of the convective transport in fingering convection in the presence of a poloidal magnetic field is consistent with the results of \citet{Harrington2019} using local DNS models of fingering convection with imposed vertical fields.
\addtext{Similarly, \citet{FrazaoFernandes2026} found that convective transport can increase slightly in the presence of horizontal fields. This suggests that the local decrease in convective transport that we observe at mid-latitudes, where strong toroidal fields are present, is more likely attributable to the shearing associated with the zonal flow than to the toroidal magnetic field itself.}

\subsection{Stratification-dominated regime}
\label{sec:slow}

We now consider the stratification-dominated (or weakly-rotating) regime where $N^2/\Omega^2>1$. We are unable to reach this regime with $\Ek=10^{-5}$ due to computational constraints as this would require $\Ra_c>8 \times 10^{10}$. Instead we use a higher value of $\Ek$ to reach this regime. Here we focus on the case $\Ek=10^{-4}$  and $\Ra_c=4\times 10^{9}$ ($\Ra_t=-1.33\times 10^{9}$), corresponding to $N^2/\Omega^2=12$. 

\begin{figure*}
	\centering
    \includegraphics[clip=true,width=0.95\textwidth]{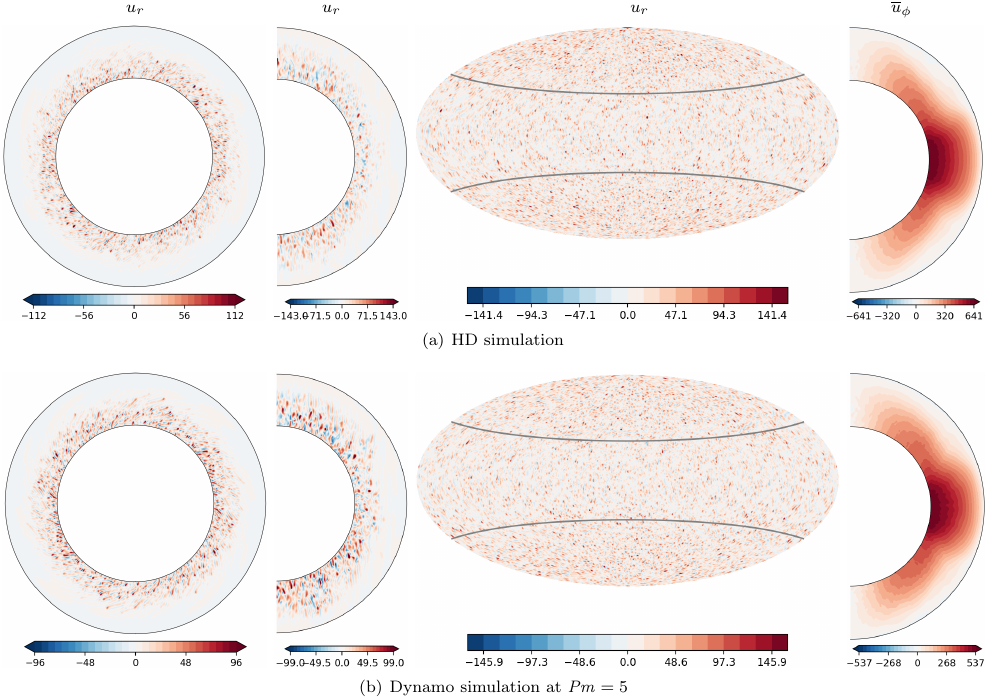}
	\caption{Snapshots of the radial and zonal velocities in (a) the hydrodynamic simulation at $\Ek=10^{-4}$ and $N^2/\Omega^2=12$ and (b) the dynamo simulation at $\Pm=5$. 
    From left to right: radial velocity in the equatorial plane, a meridional plane, and in a spherical projection at $r=1.8$, and zonal velocity in the meridional plane.}
	\label{fig:E4Rac1e10_U}
\end{figure*}

Figure~\ref{fig:E4Rac1e10_U}(a) shows the radial and zonal velocities in the HD simulation. Fingering convection takes the form of narrow, undulating fingers that are mainly aligned with the radial direction and occupy the lower half of the layer depth (where the density ratio is the smallest). The cross-sectional length of the fingers also obeys the Stern scale in this regime \citep{Tassin2024,Gray2026}.  
A prograde zonal flow forms, with strongest amplitude in the lower equatorial region. Similarly to the rotation-dominated regime, the zonal flow is in a thermo-compositional wind balance. However, in this case, the mixing is more efficient in the polar regions, and leads to an accumulation of light elements in the upper polar regions relative to the equatorial region \citep{Gray2026}. 
\addtext{The reversal of the mixing efficiency between equatorial and polar regions is again similar to the behaviour observed in standard rotating convection at large supercriticality \citep{Gastine2023}.}
The fingers in the equatorial region are visibly deflected by the zonal flows, as it exerts a strong radial shear in that region. 

\begin{figure}
	\centering
	\subfigure[]{\includegraphics[clip=true,width=0.49\textwidth]{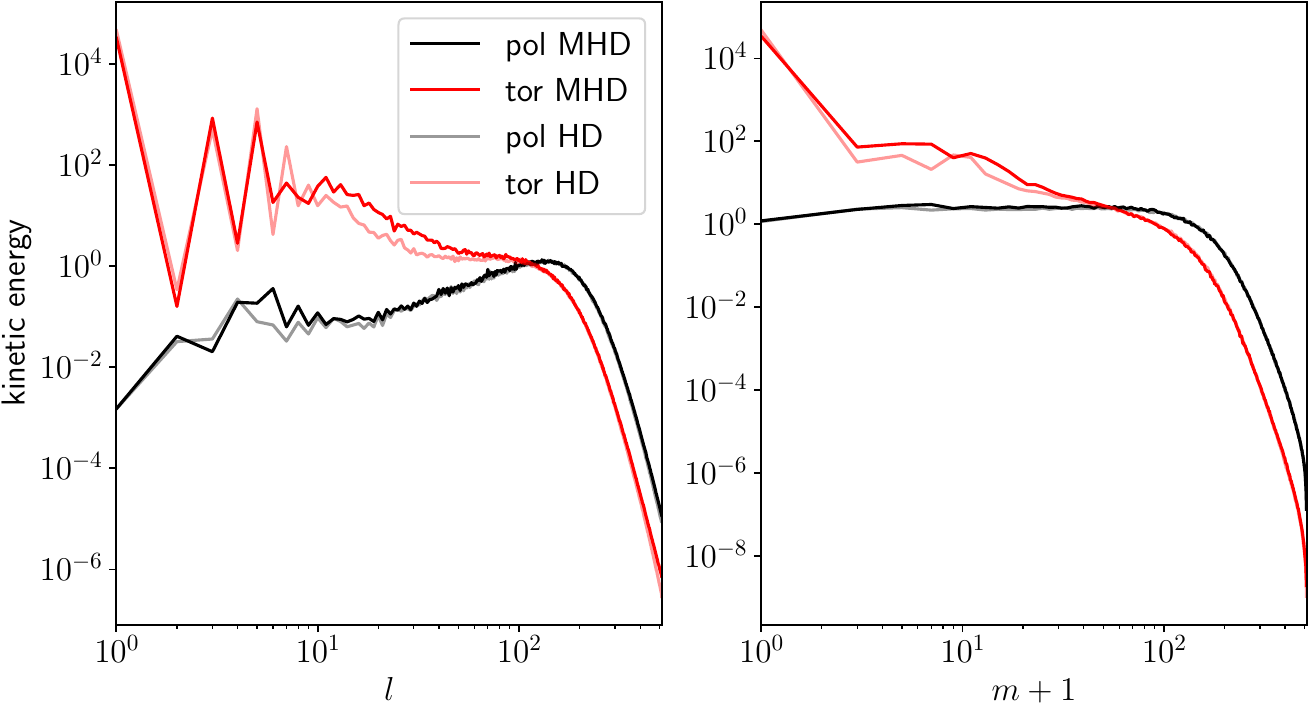}}
    \subfigure[]{\includegraphics[clip=true,width=0.49\textwidth]{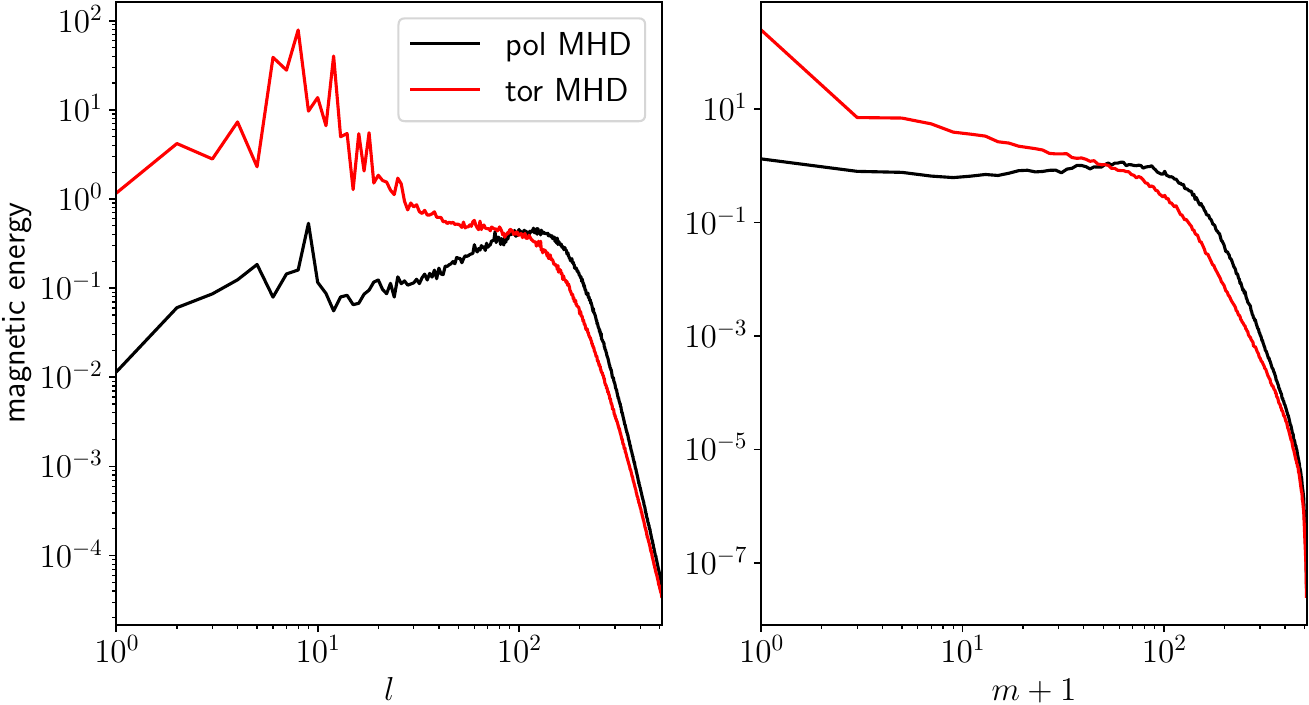}}
	\caption{Power spectra of the kinetic and magnetic energy separated into poloidal and toroidal components as a function of the spherical harmonics degree $l$ and order $m$ for $\Ek=10^{-4}$, $N^2/\Omega^2=12$ and $\Pm=5$. 
    \addtext{The power spectra of the kinetic energy in the HD simulation are also shown in (a) for comparison.}
    The spectra are averaged in radius excluding the boundary layers. The spectra are taken from a snapshot, but are representative of the fields at different times.}
	\label{fig:spec_E4Rac1e10Pm5}
\end{figure}

This flow produces a dynamo for $\Pm\geq 5$. The magnetic energy saturates at a level that is significantly smaller than the kinetic energy (approximately 50 times smaller). The flow is essentially unchanged in the presence of the magnetic field (Figure~\ref{fig:E4Rac1e10_U}(b), \addtext{and see also the comparison of the power spectra of the kinetic energy in Figure~\ref{fig:spec_E4Rac1e10Pm5}}), 
except for a decrease in the zonal flow amplitude (from $\Rey_0=309.2$ in the HD case to $\Rey_0=258.8$ for $\Pm=5$,
\addtext{whilst the non-axisymmetric flow amplitude only changes from $\Rey=37.9$ to $\Rey=36.2$).}

\begin{figure*}
	\centering
    \includegraphics[clip=true,height=5.5cm]{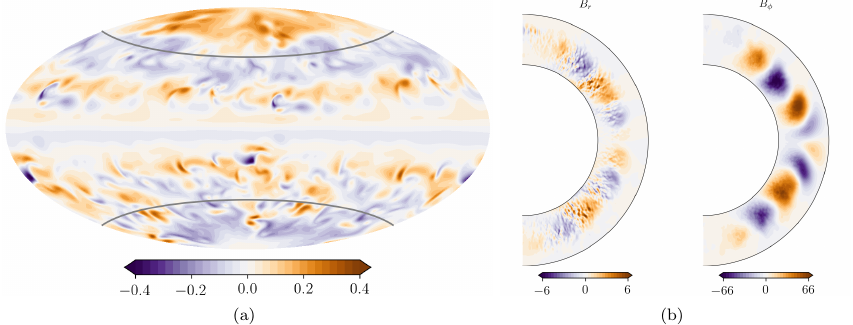}
	\caption{Snapshot of the magnetic field for $\Ek=10^{-4}$ and $N^2/\Omega^2=12$: (a) surface projection of $B_r$ at $r=r_o$ and (b) radial and azimuthal components of the axisymmetric magnetic field in a meridional plane.}
	\label{fig:B_E4Rac1e10Pm5}
\end{figure*}

Figure~\ref{fig:spec_E4Rac1e10Pm5} shows the power spectra of the kinetic and magnetic energies. Here again the spectra are extracted from snapshots, but are representative of the fields at different times. The poloidal magnetic field is multipolar with peaks around $l=10$ and the transverse finger width $l\approx 150$. The toroidal component is greater than the poloidal component at all degrees smaller than $100$, and also peaks around $l=10$. Both component are dominated by the axisymmetric mode, although only marginally for the poloidal field, which has a fairly flat slope down to the finger width on the $m$-spectrum. Snapshots of the radial magnetic field at the outer boundary and the axisymmetric magnetic field in a meridional plane are shown in Figure~\ref{fig:B_E4Rac1e10Pm5}. The banded, axisymmetric structure of $B_r$ is visible at the surface in addition to the smaller scale field, which is clearly more prominent than in the rotation-dominated case of Figure~\ref{fig:E5Rac3e9Pm5_Brsurf}. In the layer, the axisymmetric field is organised into large-scale patches (corresponding to the spherical harmonics degree $l\approx10$) that nucleate in the polar regions and gradually migrate towards the equator where they disappear. 

\subsection{Dipole-Multipole transition}
In the rotation-dominated regime, we found that dynamos produce predominantly dipolar magnetic fields of strong amplitude, defined here as having magnetic energy exceeding kinetic energy. By contrast, in the stratification-dominated regime, the magnetic fields are multipolar with large-scale axisymmetric patches spanning the full depth of the layer. The magnetic energy increases with $\Ra_c$ (as will be discussed in Section~\ref{sec:Bscaling}), but the ratio of magnetic to kinetic energies generally decreases with $\Ra_c$. Thus dynamos in the stratification-dominated regime produce relatively weak magnetic energy compared with the available kinetic energy.

\begin{figure}
	\centering
	\subfigure[]{\includegraphics[clip=true,width=0.45\textwidth]{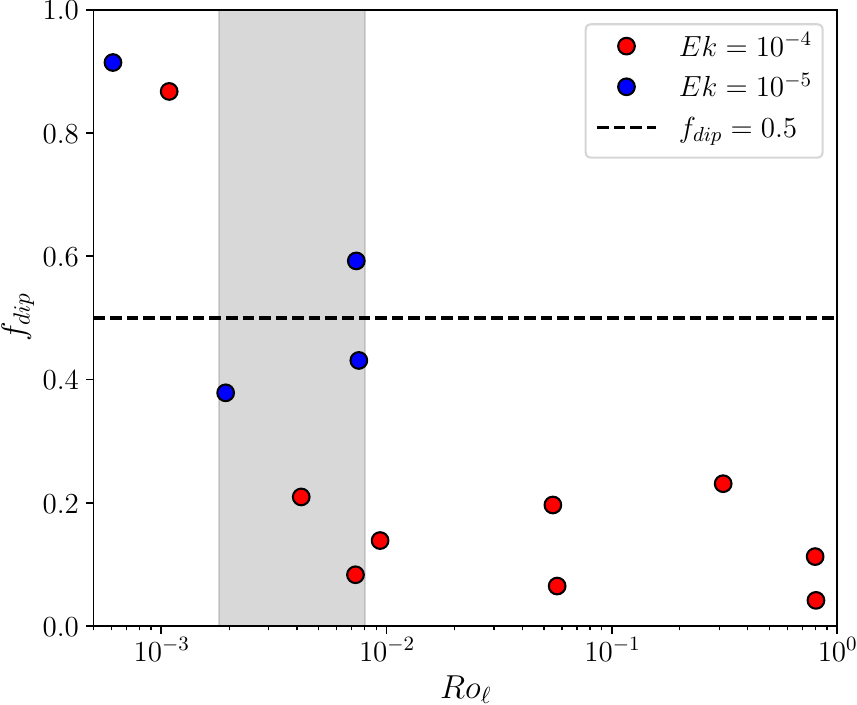}}
    \hspace{0.2cm}
	\subfigure[]{\includegraphics[clip=true,width=0.45\textwidth]{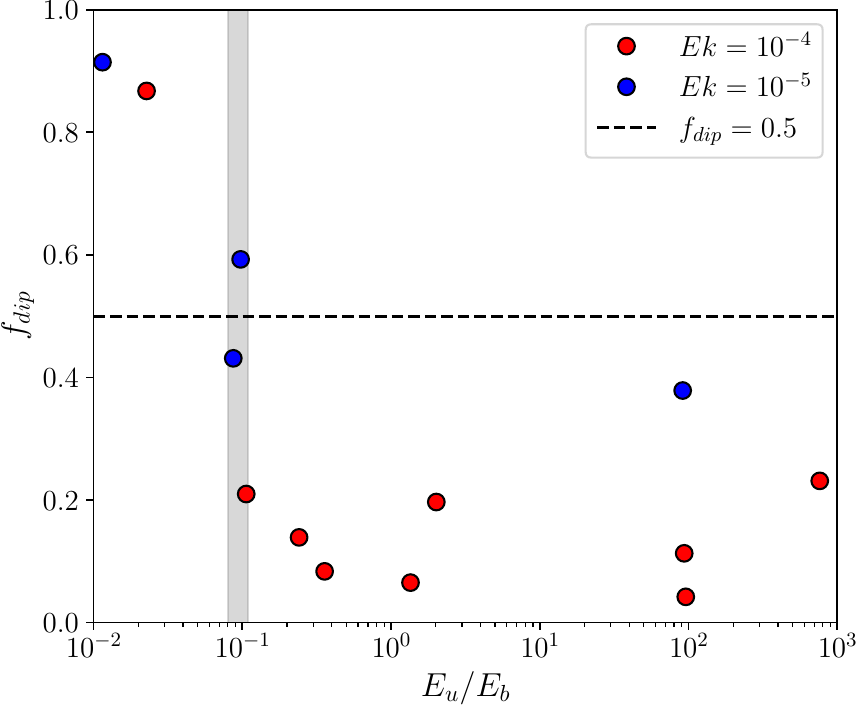}}
	\caption{Dipolar fraction $f_{dip}$ as a function of (a) the local Rossby number and (b) the kinetic to magnetic energy ratio. The dashed vertical line at $f_{dip}=0.5$ marks the lower bound for a dynamo to be classified as a dipole.
    The gray area represents the transition zone from dipolar to multipolar fields.}
	\label{fig:fdip}
\end{figure}

The transition from dipolar to multipolar magnetic fields has been extensively studied in dynamo simulations driven by standard convection \citep[\eg][]{ChristensenAubert06,Soderlund2012,Oruba2014,Menu2020}. These studies show that the dipole breaks down when inertia starts to play an important role in the dynamics. 
The importance of inertia relative to the Coriolis force at the typical flow scale $\lu^{\ast}$ is commonly quantified by the local Rossby number $\Ro_{\ell}=\Urms^{\ast}/(\Omega \lu^{\ast})$. Dipolar dynamos generally requires that $\Ro_{\ell}\lesssim0.1$ \citep{ChristensenAubert06}, indicating that the convective flow must be strongly constrained by rotation. We test whether this criterion applies to our fingering-convection dynamos by using the dipolar fraction $f_{dip}$ as a measure of the magnetic field dipolarity. $f_{dip}$ is defined as the ratio of the axial dipole strength to the field strength contained in spherical harmonics degrees $l\leq12$ at the top boundary. 
Figure~\ref{fig:fdip}(a) shows $f_{dip}$ as a function of $\Ro_{\ell}$ for our simulations, with the typical flow scale corresponding to the finger width. We find that the dipole breakdown, defined as $f_{dip}<0.5$, occurs \addtext{for fairly small $\Ro_{\ell}\approx 5\times 10^{-3}$}. The transition is not particularly sharp, however, and instead occurs over a relatively broad range of $\Ro_{\ell}$. A similar behaviour was reported by \citet{Tassin2021} in dynamo simulations driven by top-heavy (overturning) double-diffusive convection, in which both the thermal and compositional gradients are unstable. They argued that the dipole-multipole transition occurs when inertia becomes comparable to the Lorentz force (rather than the Coriolis force) and is therefore better characterised by the ratio of the kinetic energy $E_u$ to the magnetic energy $E_b$. Figure~\ref{fig:fdip}(b) shows $f_{dip}$ as a function of $E_u/E_b$ for our simulations. 
$f_{dip}$ exhibits a fairly sharp decrease around $E_u/E_b\approx0.1$, noting that our dataset contains relatively few simulations in the vicinity of the transition. \citet{Tassin2021} found a transitional value of $E_u/E_b\approx0.9$, indicating that the dipole breaks down at substantially lower levels of inertia in fingering-convection dynamos. 
Overall, both measures of the dynamical regime indicate that dipolar magnetic fields in fingering-convection dynamos persist only when inertia is relatively weak. Compared with top-heavy convection dynamos, the dipole therefore appears to be less resilient to increasing inertia, breaking down at lower values of both $\Ro_{\ell}$ and $E_u/E_b$.

\subsection{Dynamo threshold}

\begin{table*}
\begin{tabular}{l c c c c c} 
\hline \hline
\multirow{1}{*}{} & \multirow{1}{*}{WD} & \multicolumn{2}{c}{Earth} & \multicolumn{2}{c}{Mercury} \\ \cline{3-6}
 & & $N^2/\Omega^2=10^{-4}$ & $N^2/\Omega^2=10^2$ & $N^2/\Omega^2=10^{-4}$ & $N^2/\Omega^2=10^2$  \\ \hline 
$D$ (cm) & $10^{8}$ & \multicolumn{2}{c}{$10^8$} & \multicolumn{2}{c}{$10^8$} \\ 
$\nu$ (cm$^2$ s$^{-1}$) & $10^{-2}$ & \multicolumn{2}{c}{$10^{-2}$} & \multicolumn{2}{c}{$10^{-2}$} \\ 
$\rho$ (g cm$^{-3}$) & $10^{7}$ & \multicolumn{2}{c}{$10$} & \multicolumn{2}{c}{$10$} \\ 
$\Pran$ & $10^{-3}$ & \multicolumn{2}{c}{$10^{-1}$} & \multicolumn{2}{c}{$10^{-1}$} \\ 
$\Le$ & $10^4$ & \multicolumn{2}{c}{$10^3$} & \multicolumn{2}{c}{$10^3$} \\ 
$\Pm$ & $0.5$ & \multicolumn{2}{c}{$10^{-6}$} & \multicolumn{2}{c}{$10^{-6}$} \\ 
$\Ek$ & $10^{-15}-10^{-9}$ & \multicolumn{2}{c}{$10^{-14}$} & \multicolumn{2}{c}{$10^{-12}$} \\ 
$\Rey_{\ell}$ & $10$ & \multicolumn{2}{c}{$1$} & \multicolumn{2}{c}{$1$} \\ 
$\Ra_c$ & $10^{36}$ & $10^{26}$ & $10^{32}$ & $10^{22}$ & $10^{28}$ \\ 
$\lu$ & $5\times10^{-8}$ & $10^{-5}$ & $3\times10^{-7}$ & $10^{-4}$ &  $3\times10^{-6}$ \\ 
$\leta$ & $4\times10^{-8}$ & $0.01$ & $5\times 10^{-4}$  & $0.2$ & $5\times 10^{-3}$ \\ 
$\Rm$ & $10^{15}$ & $10^4$ & $10^7$ & $100$ & $10^5$ \\
\addtext{$\Ro_{\ell}$} & \addtext{$1-10^{6}$} & \addtext{$10^{-4}$} & \addtext{$0.1$} & \addtext{$10^{-4}$} & \addtext{$0.1$}\\ 
$\Brms^{\ast}$ (G) & $10^{5}-10^6$ & $10^{-3}$ & $0.6$ & $8\times10^{-5}$ & $0.03$ \\
$\Urms^{\ast}$ (cm s$^{-1}$) & $10^{-2}$ & $10^{-5}$ & $3\times10^{-4}$ & $10^{-6}$ & $3\times10^{-5}$ \\
$E_u/E_b$ & $10^{-7}-10^{-9}$ & $10^{-4}$ & $10^{-6}$ & $10^{-3}$ & $10^{-5}$ \\
\hline \hline
\end{tabular}
\caption{Parameters and kinetic and magnetic properties of fingering convection estimated for WDs and terrestrial planets. 
\addtext{For the diffusion coefficients and density, we use values given in \citet{Schubert2011,Olson2015} for planets and \citet{Fuentes2024} (for $\rho$, $\nu$, $\kappa_t$ and $\eta$) and \citet{Schwab2019} (for $\kappa_c$) for WDs.}
For WDs, we use $\Omega=10^{-9}-10^{-3}$ s$^{-1}$ \citep{Ferrario2020}. The compositional Rayleigh number is calculated using $Ra_c=-N_c^2 D^3 R_o/(\nu \kappa_c)$, where the outer radius is $R_o=2.5D$ in our setup. For WDs, we use $N^2=0.1$ s$^{-2}$ \citep{CastroTapia2025}. For the planets, we use $N^2/\Omega^2=10^{-4}$ for the rotation-dominated regime and $N^2/\Omega^2=10^2$ for the stratification-dominated regime. In both case, we assume that $\Rrho-1\approx 1$ so that $|Ra_t|\approx\Ra_c/\Le$. $\lu$ and $\leta$ are computed using equations~\eqref{eq:Lstern} and \eqref{eq:leta} and given in units of $D$. $\Rey_{\ell}$ is the local Reynolds numbers calculated using equation~\eqref{eq:Rel}. The magnetic Reynolds number $\Rm$ is calculated from equation~\eqref{eq:Rm}. 
\addtext{$\Ro_{\ell}=\Urms^{\ast}/(\Omega \lu^{\ast})$ is the local Rossby number at the finger scale.} 
$\Brms^{\ast}=\Brms \sqrt{\mu_0 \rho} \nu/D$ is the dimensional magnetic field strength in the layer estimated from equation~\eqref{eq:Bscaling}. $\Urms^{\ast}=(\Rey_{\ell}/\lu) \nu/D$ is the typical dimensional flow velocity. $E_u/E_b$ is the predicted ratio of kinetic to magnetic energies.}
\label{tab:Params}
\end{table*}

\begin{figure}
	\centering
    \includegraphics[clip=true,width=0.49\textwidth]{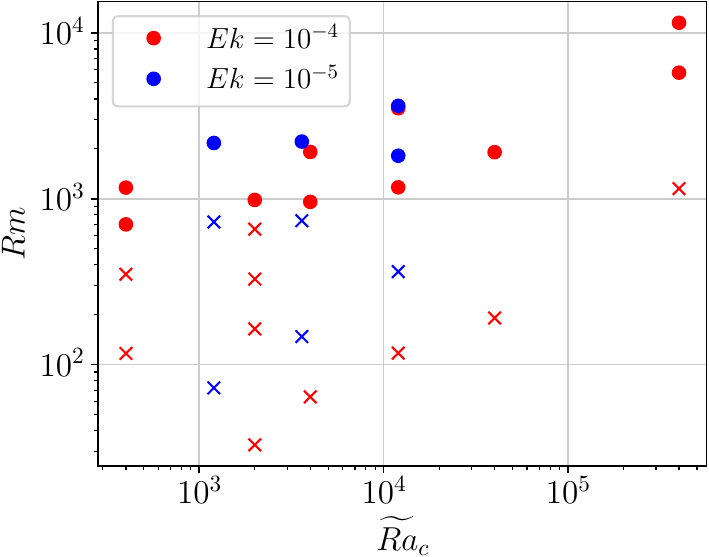}
	\caption{Simulations in the parameter space $\Rm$ (defined in ~\eqref{eq:Rm}) vs $\widetilde{\Ra}_c=\Ra_c\Ek$. Crosses correspond to failed dynamos and circles to successful dynamos.}
	\label{fig:Rm}
\end{figure}

In our dynamo simulations, we obtained dynamo action for $\Pm>1$ (\ie $\nu>\eta$). 
Whilst white dwarfs have $\Pm$ close to unity ($\Pm\approx0.5$), the gap is considerable for terrestrial planetary cores, where $\Pm\approx10^{-6}$. However, the decrease of the critical $\Pm$ with increasing Rayleigh numbers (Figure~\ref{fig:diag}(b)) suggests that fingering-convection dynamos at low $\Pm$ may exist if simulations could be performed at the larger values of $\Ra_c$ relevant to astrophysical systems. Dynamo driven by fingering convection might still therefore be relevant for both planetary and stellar interiors. Here we evaluate the parameter dependence of the dynamo threshold to deduce a minimum requirement for dynamo action.

We assume that the dynamo threshold is controlled by a magnetic Reynolds number, $\Rm$, which must exceed a critical value $\Rm_c$. In standard convection-driven dynamo models, the magnetic Reynolds number is usually defined as $\Rm_D=\Urms^{\ast} D/\eta$. The minimum magnetic Reynolds number required for dynamo action in these simulations is $\Rm_D\approx 50$ \citep{ChristensenAubert06}. In our simulations, we find that dynamo action requires $\Rm_D\gtrsim100$, suggesting that fingering convection may be less efficient at driving a dynamo than standard convection, at least within the parameter space accessible to DNS.

However, this definition of the magnetic Reynolds, based on dynamo action operating at large scales, is not appropriate to measure the efficiency of dynamo action for fingering convection. 
Indeed, whilst the dynamo produces coherent magnetic fields on large scales (\ie the system size) in both the rotation-dominated regime (a dipole) and in the stratification-dominated regime (a multipole with layer-deep axisymmetric patches), the flow responsible for the generation of the poloidal magnetic field occurs at the much smaller finger size. The relevant Reynolds number should therefore incorporate this scale separation between the magnetic diffusion at the system-size and the induction by the flow at the finger size \citep{Tobias2021}. 
Accordingly, we define the magnetic Reynolds number as the ratio of the magnetic diffusion timescale $D^2/\eta$ to the advection timescale $\lu^{\ast} /\Urms^{\ast}$, where $\lu^{\ast}$ is the dimensional transverse finger width. Hence,
\begin{eqnarray}
    \Rm = \frac{\Urms^{\ast} D^2}{\ell_u^{\ast} \eta} = \frac{\Rey_{\ell} \Pm}{\lu^2},
    \label{eq:Rm}
\end{eqnarray}
where the local Reynolds number is $\Rey_{\ell}=\Urms^{\ast} \ell_u^{\ast}/\nu$ and $\lu=\lu^{\ast}/D$.  
Figure~\ref{fig:Rm} shows the values of $\Rm$ around the dynamo threshold. We find that a critical $\Rm$ of $\Rm_c\approx700-5000$ is required for dynamo action depending on $\widetilde{\Ra}_c$. Larger values of $\Rm_c$ are required at larger $\widetilde{\Ra}_c$, so we will adopt $\Rm_c=5000$ as the minimum requirement for dynamo action when extrapolating to astrophysical objects where we expect $\widetilde{\Ra}_c>10^{10}$ (see Table~\ref{tab:Params}).

\begin{figure}
	\centering
	\subfigure[]{\includegraphics[clip=true,height=6.5cm]{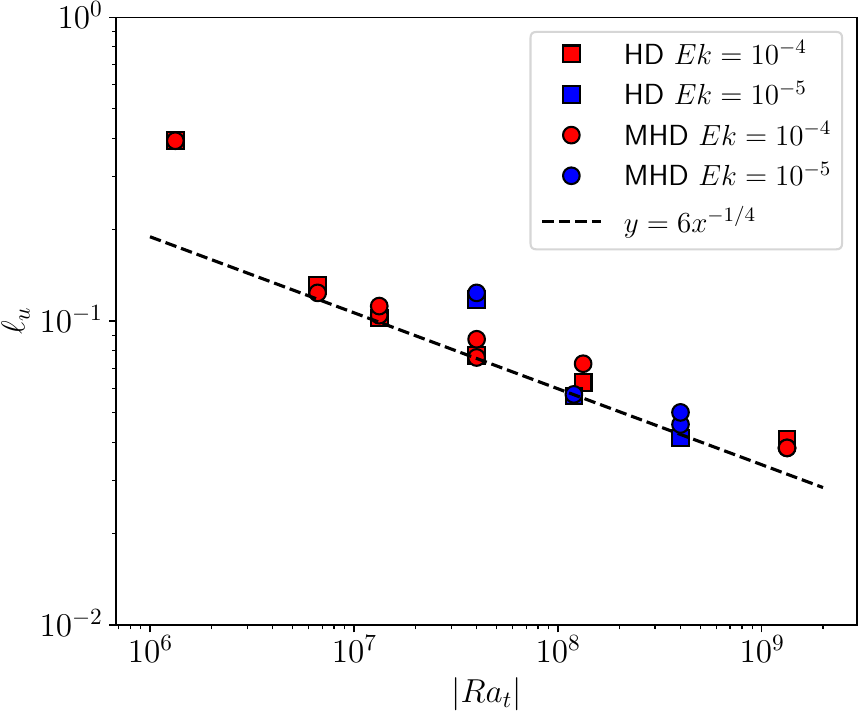}}\hspace{0.4cm}
    \subfigure[]{\includegraphics[clip=true,height=6.5cm]{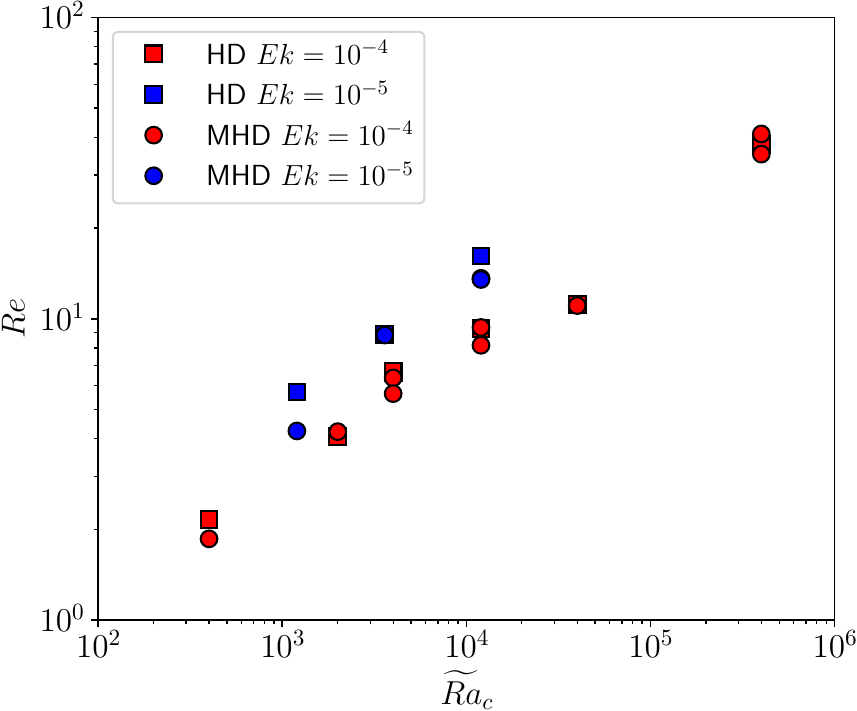}}
	\caption{\addtext{(a) Transverse finger width $\lu$ as a function of the thermal stratification measured by $|\Ra_t|$. 
    (b) Reynolds number based on the non-axisymmetric flow amplitude as a function of $\widetilde{\Ra}_c=\Ra_c\Ek$.}}
	\label{fig:length_Re}
\end{figure}

To determine typical estimates for $\Rm$ in astrophysical objects, we need to estimate $\Rey_{\ell}$ and $\lu$.
For the finger width, we adopt the Stern scale and use an empirical fit obtained from our HD simulations \citep{Guervilly2022,Gray2026}:
\begin{eqnarray}
\lu\approx 6 |\Ra_t|^{-1/4}.
\label{eq:Lstern}
\end{eqnarray}
\addtext{The validity of using the Stern scale in the presence of magnetic fields is assessed in Figure~\ref{fig:length_Re}(a), which compares $\lu$ in HD and dynamo simulations. $\lu$ corresponds to the transverse lengthscale of most energetic poloidal flow and is calculated from the spectral peak of the poloidal kinetic energy (spherical harmonic degree $l_{peak}$) as $\lu=\pi r_i/l_{peak}$ as in \citet{Gray2026}. As discussed earlier when comparing the power spectra for the rotation-dominated and the stratification-dominated regimes (Figures~\ref{fig:spec_E5Rac3e9Pm5}(a) and \ref{fig:spec_E4Rac1e10Pm5}(a)), no significant change in the finger width occurs in the presence of magnetic fields in our dynamo simulations, so the Stern scale remains a good approximation for sufficiently supercritical Rayleigh numbers ($\widetilde{\Ra}_c\gtrsim10^3$, see \citet{Gray2026} for further detail).}
Estimates of $\lu$ are given in Table~\ref{tab:Params} for WDs and terrestrial planets. To obtain estimates of the Rayleigh numbers, we used $N^2\approx0.1$ s$^{-2}$ for the crystallising core of WDs \citep{CastroTapia2025}.
The rotation period of magnetised WDs varies greatly, from values around 1 hr to greater than 100 yrs for strongly magnetised WDs \citep{Ferrario2020}. 
This clearly places the WD in the stratification-dominated regime with $N^2/\Omega^2\gtrsim10^5$.
For the planets, we consider the possibility of dynamo action over a wide range of $N^2$, from $N^2/\Omega^2=10^{-4}$ to $10^2$, to cover estimates proposed for the stable layer at the top of the Earth's core \citep{Helffrich2010,Buffett2010,Gastine2020}. We translate these estimates of $N^2$ into corresponding values of $\Ra_c$ and $\Ra_t$, focusing on the range $\Rrho-1\approx 1$ relevant to our DNS, so that $|\Ra_t|\approx\Ra_c/\Le$ (see Table~\ref{tab:Params} for estimates of the fluid parameters).

\addtext{For the convective velocity, Figure~\ref{fig:length_Re}(b) compares the Reynolds number $\Rey$ based on the non-axisymmetric flow amplitude in the HD and dynamo simulations. The presence of magnetic fields tends to decrease $\Rey$ slightly if at all. As discussed in Section~\ref{sec:rapid}, this reflects the disruption of the radial flows in the equatorial region in the rotation-dominated regime due to the intensification of the zonal flow and/or the presence of strong toroidal magnetic fields. Since the effect of the magnetic fields on the globally-averaged convective velocity is relatively minor,}
we adopt the scaling obtained in our previous HD study, which found that $\Rey_{\ell}$ remains approximately constant, with $\Rey_{\ell}\approx0.5$, over a wide range of $\Ra_c$ and $\Ek$ \citep{Gray2026}. However, because that study considered fixed values of $\Pran$ and $\Rrho$, it could not establish the dependence of $\Rey_{\ell}$ on these parameters. \citet{Brown2013} and \citet{Tassin2024} both predicted a scaling of $\Rey_{\ell}\sim\Pran^{-1/2}$, with an additional dependence on $\Rrho$. Here, we adopt the $\Pran^{-1/2}$ scaling but neglect the dependence on $\Rrho$, as it is unlikely to significantly affect our order-of-magnitude estimate over the range $\Rrho-1\approx1$ considered here. Thus we use 
\begin{eqnarray}
\Rey_{\ell}\approx a\Pran^{-1/2}, 
\label{eq:Rel}
\end{eqnarray}
where the coefficient $a=0.3$ is determined by fitting the results of \citet{Gray2026}. This yields an estimate $\Rey_{\ell}\approx10$ for WD and $\Rey_{\ell}\approx1$ for terrestrial planets.

Finally, using these estimates for the flow velocity and finger width, equation~\eqref{eq:Rm} gives $\Rm=10^4-10^7$ for the Earth and $\Rm=100-10^5$ for Mercury, with the lower bound in the rotation-dominated regime. These results suggest that, whilst a fingering-convection dynamo is unlikely to operate in Mercury in the rotation-dominated regime where $\Rm\ll\Rm_c$, it remains possible if $N^2/\Omega^2\gtrsim 1$. 
For the Earth, the dynamo criterion $\Rm>\Rm_c$ is met for $N^2/\Omega^2\gtrsim10^{-4}$.

For WDs, the dynamo criterion is far less stringent than that for terrestrial cores because magnetic diffusivity and viscosity have similar values. We estimate $\Rm\approx10^{15}$, comfortably exceeding the minimum requirement for dynamo action. 
A fingering-convection dynamo might therefore be in operation during the crystallisation phase of WDs.

\subsection{Scaling for the magnetic field strength}
\label{sec:Bscaling} 

\begin{figure}
	\centering
	\subfigure[]{\includegraphics[clip=true,width=0.45\textwidth]{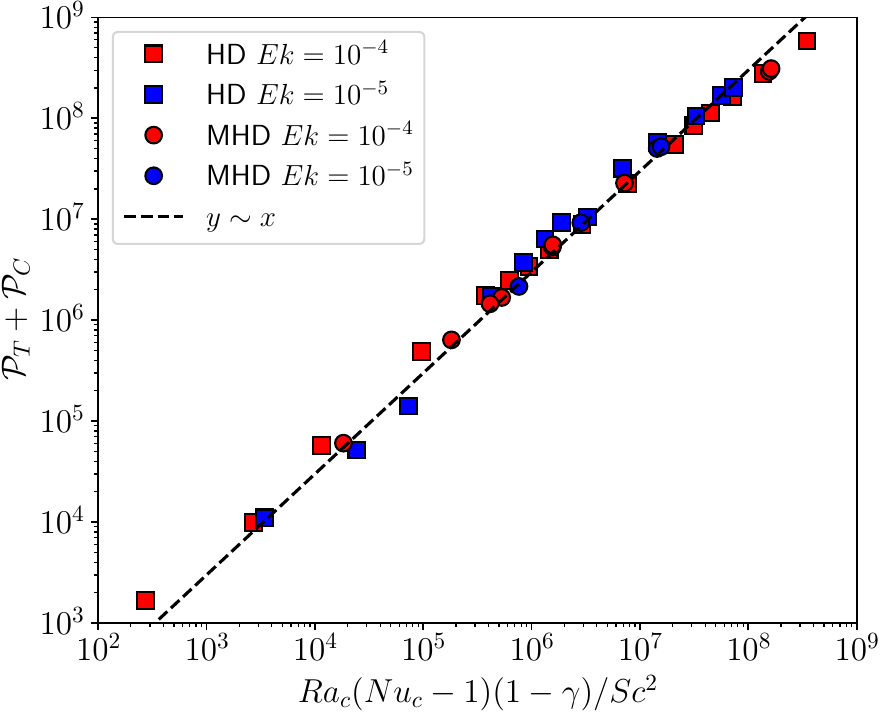}}
    \subfigure[]{\includegraphics[clip=true,width=0.45\textwidth]{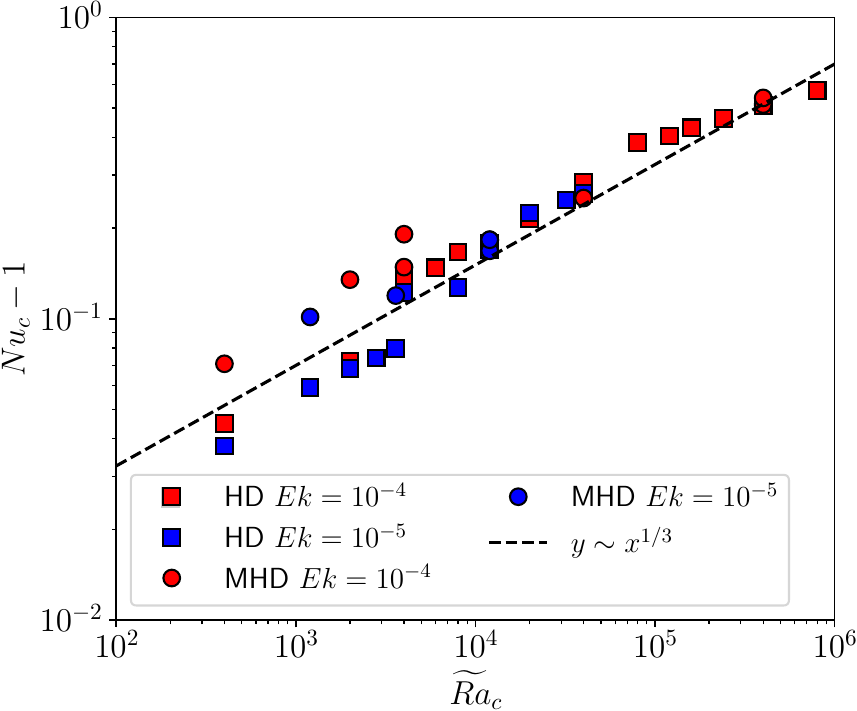}}
	\caption{(a) Verification of the scaling~\eqref{eq:Pbuoy} for the total buoyancy power in our hydrodynamic (HD) and dynamo (MHD) simulations. The HD simulations are taken from \citet{Guervilly2022}. (b) Verification of the scaling law of the compositional Nusselt number $Nu_c$ as a function of the reduction compositional Rayleigh number $\widetilde{\Ra}_c=\Ra_c \Ek$.}
	\label{fig:scaling_check}
\end{figure}

To obtain a scaling for the magnetic field strength as a function of the model parameters, we follow the argument of \citet{ChristensenAubert06,Davidson2013} that proposed that the magnetic field strength is controlled by the available convective power. The sum of the magnetic and viscous dissipation (denoted $\Deta$ and $\Dnu$ respectively) must balance the total buoyancy power in a statistically steady state. Following \citet{Tassin2024}, the total buoyancy power due to thermal and compositional sources (denoted $\Pt$ and $\Pc$) can be approximated as
\begin{eqnarray}
    \Pt + \Pc \sim  \frac{\Ra_c}{\Sc^2}(\Nu_c -1) (1-\gamma),
    \label{eq:Pbuoy}
\end{eqnarray}
with $\gamma$ the turbulent flux ratio
\begin{eqnarray}
    \gamma = \Rrho \Le \frac{(\Nu_t -1)}{(\Nu_c -1)}.
\end{eqnarray}
Figure~\ref{fig:scaling_check}(a) shows that the relation \eqref{eq:Pbuoy} is well verified in our HD and dynamo simulations. Defining the ratio of magnetic dissipation to the total dissipation
\begin{eqnarray}
    f_{\eta} = \frac{\Deta}{\Deta+\Dnu},
    \label{eq:feta}
\end{eqnarray}
and a magnetic dissipation lengthscale $\leta$,
\begin{eqnarray}
    \leta^2 \sim \frac{1}{\Pm} \frac{\Brms^2}{\Deta},
    \label{eq:leta}
\end{eqnarray}
where $\Brms$ is the \rms dimensional magnetic field strength calculated from the total magnetic energy in the layer.  
Hence,
\begin{eqnarray}
    \Deta+\Dnu = \frac{\Deta}{f_{\eta}} \approx \frac{\Brms^2}{ f_{\eta} \Pm  \leta^2}.
\end{eqnarray}
In a steady-state, $\Deta+\Dnu=\Pt + \Pc$, and so we get
\begin{eqnarray}
   \Brms^2 \sim f_{\eta} \Pm \leta^2 \frac{\Ra_c}{\Sc^2}(\Nu_c -1) (1-\gamma).
\end{eqnarray}

Power-law scaling of the form $\Nu_c - 1 \sim \Ra_c^{1/3}$ has been proposed for non-rotating fingering convection \citep{Radko2000,Hage2010,Yang2015} and has been found to provide reasonable agreement with simulation data \citep{Yang2015,Tassin2024}. For rotating fingering convection, we find that $Nu_c$ also depends on $\Ek$, and that a power-law dependence of the form $\Nu_c - 1 \sim \widetilde{\Ra}_c^{1/3}$ provides 
\addtext{an approximate} fit to both our HD and MHD data (Figure~\ref{fig:scaling_check}(b)). 
\addtext{However, we note that the dependence on $\Ra_c$ becomes somewhat shallower at larger $\Ra_c$. A similar trend was reported by \citet{Tassin2024} and \citet{Gray2026}, who found $\Nu_c-1 \sim \Ra_c^{0.27}$. \citet{Tassin2024} attributed this departure from the asymptotic $1/3$ law to the contribution of boundary-layer dissipation in DNS, whereas the $1/3$ law based on the Grossmann-Lohse theory \citep{Grossmann2000,Yang2015} assumes that dissipation is dominated by the bulk. In the following, we adopt the theoretically motivated $1/3$ scaling when deriving the scaling for the magnetic field strength for astrophysical objects, but note that using an exponent of $0.27$ instead has only a modest impact on the field-strength estimates presented in Section~\ref{sec:application}. Figure~\ref{fig:scaling_check}(b) also shows that MHD simulations yield slightly larger values of $\Nu_c$ than their HD counterparts at small $\widetilde{Ra}$ in the rotation-dominated regime, while still remaining broadly consistent with the $1/3$ scaling. In the stratification-dominated regime, the HD and MHD results are essentially indistinguishable. This behaviour is consistent with the influence of the magnetic field on the flow discussed above.}
\addtext{Using the $1/3$ law,} we therefore get
\begin{eqnarray}
   \Brms \approx b f_{\eta}^{1/2} \Pm^{1/2} \leta \Ra_c^{2/3} \Ek^{1/6} \Sc^{-1},
   \label{eq:Bscaling}
\end{eqnarray}
where $b$ is a factor to be determined empirically and $\Brms$ is given in units of $\sqrt{\mu_0 \rho} \nu/D$.
Here we have assumed that $\gamma$ is constant for $\Rrho$ close to unity, although it might have some unknown dependence on $\Pran$ and $\Le$ \citep{Tassin2024}.

\begin{figure}
	\centering
	\subfigure[]{\includegraphics[clip=true,height=6.5cm]{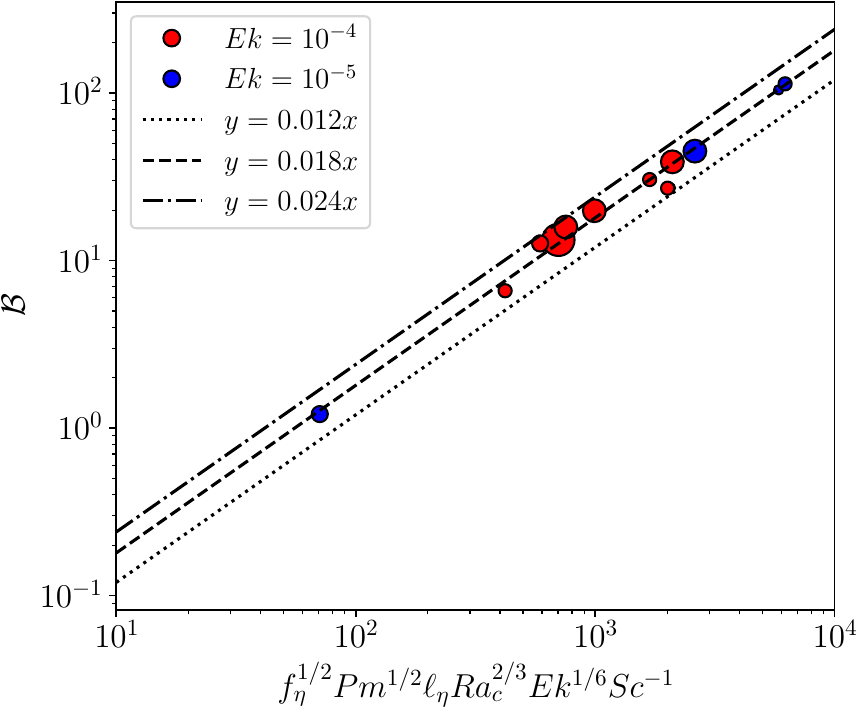}}
    \subfigure[]{\includegraphics[clip=true,height=6.5cm]{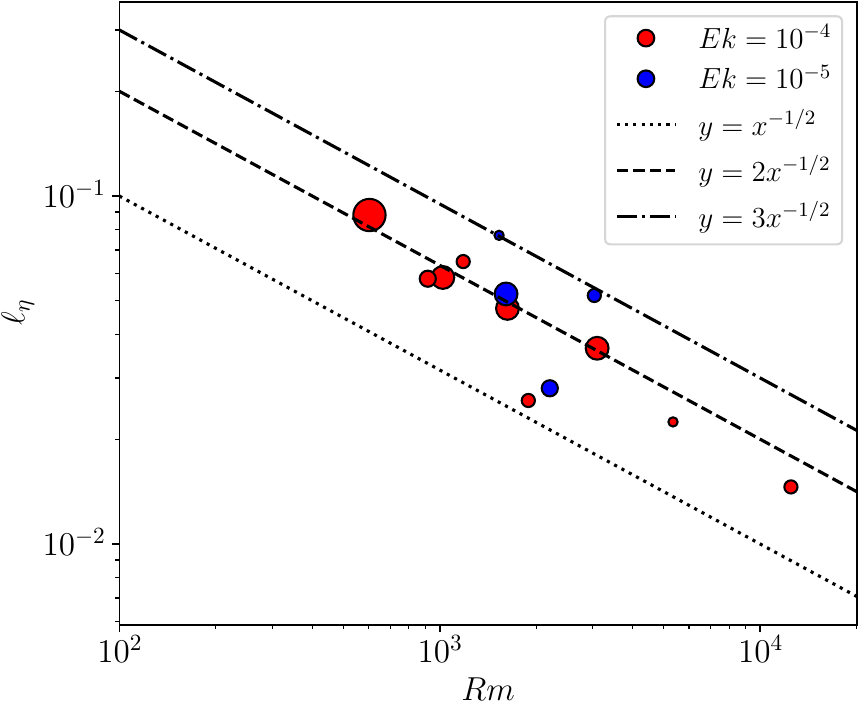}}
	\caption{(a) Magnetic field strength (in units of $\sqrt{\mu_0 \rho} \nu/D$) as a function of the scaling \eqref{eq:Bscaling}.
    (b) Magnetic dissipation scale $\leta$ as a function of $\Rm$. The marker size is proportional to $\Pm$.}
	\label{fig:Bscaling}
\end{figure}

Figure~\ref{fig:Bscaling}(a) shows how the scaling~\eqref{eq:Bscaling} compares with our simulation data where $f_{\eta}$ and $\leta$ are computed from equations~\eqref{eq:feta} and \eqref{eq:leta} respectively. Although our dataset is limited, it provides support for the theoretical scaling, with a best-fit factor of $b=0.018$.

\begin{figure}
	\centering
	\includegraphics[clip=true,height=6.5cm]{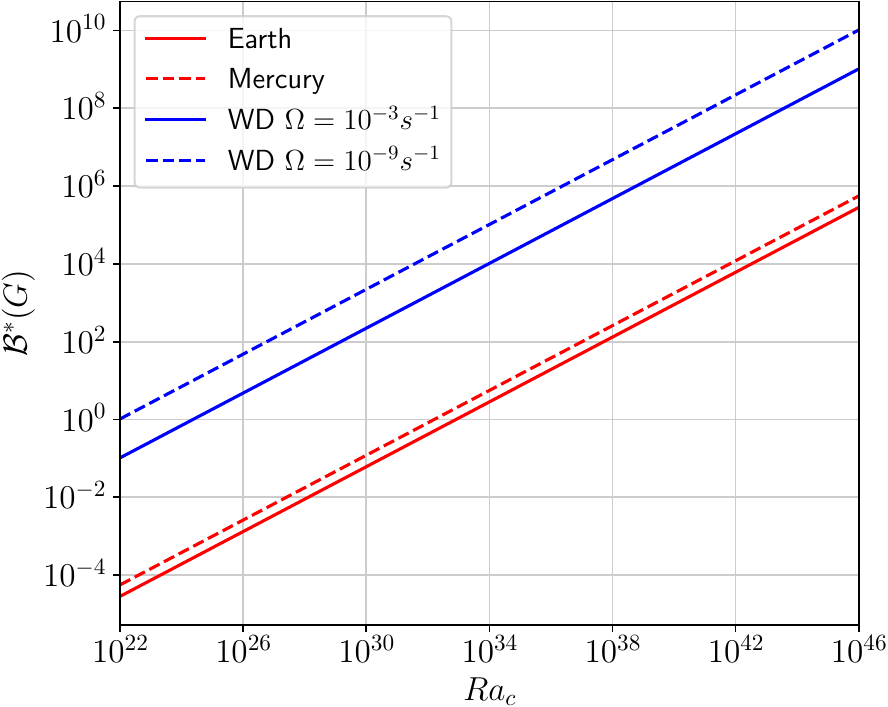}
	\caption{Dimensional magnetic field strength as a function of the compositional Rayleigh number extrapolated from the scaling \eqref{eq:Bscaling} for the values of astrophysical objects.}
	\label{fig:Bextrapolation}
\end{figure}

To estimate $\leta$ in astrophysical objects, we assume that \citep[\eg][]{Christensen2004}
\begin{equation}
    \leta \approx c\Rm ^{-1/2},
    \label{eq:leta2}
\end{equation}
where $c$ is a constant to be determined empirically. Figure~\ref{fig:Bscaling}(b) represents $\leta$ as a function of $\Rm$ (computed using definition~\eqref{eq:Rm}) in our dynamo simulations and shows that the scaling is a good fit to the data for $c=2$.

Finally, combining the scaling law~\eqref{eq:Bscaling} with $b=0.018$ and $\leta\approx 2\Rm^{-1/2}$, together with $\Rm$ determined from~\eqref{eq:Rm}, the finger width given by~\eqref{eq:Lstern}, and the local Reynolds number from~\eqref{eq:Rel}, the scaling for the dimensionless magnetic field strength (in units of $\sqrt{\mu_0 \rho} \nu/D$) can be expressed solely in terms of the input parameters:
\begin{eqnarray}
   \Brms \approx  0.4 f_{\eta}^{1/2} \Ra_c^{2/3} |\Ra_t|^{-1/4} \Ek^{1/6} \Pran^{1/4} \Sc^{-1}.
   \label{eq:Bscaling2}
\end{eqnarray}

For completeness, using the definitions of the dimensionless numbers given in Section~\ref{sec:model} (with the outer radius $R_o=2.5D$ as in our setup), the scaling for the corresponding dimensional magnetic field strength is 
\begin{eqnarray}
   \Brms^{\ast} \approx 0.6 f_{\eta}^{1/2} \frac{ (\kappa_c D |N_c^2|^{2})^{1/3} (\mu_0 \rho)^{1/2}}{\Omega^{1/6} |N_t^2|^{1/4}}.
   \label{eq:Bscaling_dim}
\end{eqnarray}
We note that the magnetic field strength does not depend on the magnetic, thermal and viscous diffusivity coefficients (assuming that $f_{\eta}$ is independent of $\eta$ and $\nu$) and only weakly on the rotation rate. Faster rotation leads to a decrease of $\Brms^{\ast}$ because of the Nusselt number dependence on $\Ek^{1/3}$, \ie faster rotation leads to a decrease of the efficiency of the convective transport.

\section{Application to white dwarfs and terrestrial planets}
\label{sec:application}
We can now determine an estimate for the magnetic field strength that would be produced by fingering convection in astrophysical objects.
Figure~\ref{fig:Bextrapolation} shows $\Brms^{\ast}$ plotted as a function of the compositional Rayleigh number for values of the parameters estimated for astrophysical objects assuming $f_{\eta}\approx1$ (Table~\ref{tab:Params}). 
The approximation that $f_{\eta}\approx1$ for astrophysical objects can be justified a posteriori by assuming that the viscous dissipation occurs at the finger width, and so the ratio of the dissipation can be estimated as $\Deta/\Dnu\approx (\Brms^2 \lu^2)/(\Pm \Urms^2 \leta^2)$, which is much greater than unity for all the values quoted in Table~\ref{tab:Params}.  

For terrestrial planets, the only difference in the input parameters used for the Earth and Mercury is the rotation rate, with Mercury being a slower rotator than the Earth. For the Earth, we get an estimated internal field strength of $10^{-3}$ G for the rotation-dominated regime ($N^2/\Omega^2=10^{-4}$) and $0.6$ G for the stratification-dominated regime ($N^2/\Omega^2=10^{2}$). The present-day internal geomagnetic field, estimated from propagation of torsional oscillations inside the core, is approximately $40$ G \citep{Gillet2010}. Our study therefore suggests that fingering-convection dynamo could contribute to at most $1\%$ of the total geomagnetic field strength for strong stratification and less than $0.01\%$ for weak stratification.

For Mercury, focusing on the stratification-dominated regime, which satisfies the requirement $\Rm>\Rm_c$ for the dynamo threshold established in the previous section, we estimate an internal field strength of $0.03$ G. 
However, the field strength at the top of the dynamo region can be significantly smaller than the internal field strength within the dynamo region. Indeed, the toroidal component accounts for approximately $60–80\%$ of the total magnetic energy within the layer, but remains confined to the electrically conducting fluid under an electrically insulating top boundary condition \addtext{(modelling the rocky mantle of low electric conductivity)}. The poloidal field strength at the top boundary of the model is only approximately $1–10\%$ of the total internal field strength in our simulations.
This corresponds to an observable magnetic field strength of at most $0.003$ G, which is of the same order of magnitude as Mercury's observed field \citep{Anderson2012}. Fingering convection could therefore plausibly drive the dynamo in Mercury, or at least contribute a substantial fraction of the observable field at the core–mantle boundary.

In WDs, for $\Ra_c=10^{36}$ (corresponding to $N^2=0.1$ s$^{-2}$ and for $\Rrho-1\approx 1$ as above), we get an estimated field strength of $0.1-1$ MG for the internal field within the fingering convection layer depending on the rotation rate, with the very slow rotators ($\Omega \sim 10^{-9}$ s$^{-1}$) producing stronger fields. 
\addtext{For stellar interiors, the electrically insulating top boundary might not be very representative of the magnetic properties for the layer above the dynamo region. Since the magnetic field strength at the top of the dynamo region can be sensitive to the choice of magnetic boundary conditions \citep[\eg][]{Thelen2000,Kolhey2022,Naskar2022}, we do not attempt to estimate an observable magnetic field strength at the surface of WDs. Instead, assuming that there is no other mechanism to amplify the magnetic field inside the star and that the field can be effectively transported by advection or diffusion from the top of the dynamo region to the surface of the star \citep{Camisassa2024,CastroTapia2024b,FrazaoFernandes2026},
we can only infer an upper limit for the observable surface magnetic field corresponding to the estimated internal field strength.}
\addtext{Internal core} 
magnetic fields of the order of $100$ MG 
for the very slow rotators would require huge compositional buoyancy driving (of the order of \addtext{$\Ra_c=10^{41}$}).

\section{Conclusion}
We have used direct numerical simulations to investigate dynamo action driven by fingering convection in a stably-stratified rotating fluid layer. Across the explored parameter range, we find that fingering convection is capable of sustaining large-scale magnetic fields irrespective of the relative strength of stratification and rotation. The magnetic field adopts either an axial dipole or a multipolar configuration consisting of layer-spanning axisymmetric patches, and undergoes periodic latitudinal migrations. The transition from predominantly dipolar to multipolar fields typically occurs once the kinetic energy exceeds approximately a tenth of the magnetic energy. In contrast, for dynamos driven by top-heavy convection, this transition occurs when the kinetic and magnetic energies become approximately equal \citep{Tassin2021}, suggesting that dipolar fields generated by fingering-convection dynamos break down more readily as inertial effects become stronger relative to the Lorentz force.

The most notable magnetic feedback on the flow occurs in the rotation-dominated regime, where the strong poloidal field in the polar regions leads to a regional enhancement of the convective mixing efficiency. This enhancement reverses the latitudinal gradient of the axisymmetric composition relative to the HD case. The resulting sign change in the thermo-compositional wind balance then leads to a reversal in the direction of the zonal flow in the equatorial region. This reversal is also accompanied by an intensification of the zonal flow, which enhances the shear of the radial flows in the equatorial region. Consequently, this nonlinear feedback further amplifies the regional differences in mixing efficiency.

Combining theoretical scalings for the magnetic field strength, convective velocity, and finger width with empirical fits to our dynamo and HD simulation data, we obtain order-of-magnitude estimates for these quantities in astrophysical objects. For WDs, we estimate characteristic convective velocities of $\sim 10^{-2}$ cm s$^{-1}$ for fingers with a transverse width of $\sim 10$ cm. This velocity is more than three orders of magnitude larger than that predicted by \citet{Fuentes2024} from mixing-length theory for low P\'eclet number convection. 
\addtext{At the finger size, this velocity would correspond to local Reynolds number of the order of 10 and local Rossby number of unity even for the fast rotators (with period of rotation period of order 1 hr), so we expect fingering convection to remain laminar and weakly constrained by rotation.}
Our scaling laws further imply internal magnetic field strengths of order $0.1-1$ MG within the dynamo region, 
\addtext{which we take as an upper limit for the observable surface fields assuming that the field can be effectively transported by advection or diffusion from the top of the dynamo region to the surface of the star \citep{Camisassa2024,CastroTapia2024b,FrazaoFernandes2026}}. 
Fingering convection may therefore provide a plausible mechanism for generating magnetic fields in weakly magnetised WDs, although it is unlikely to account for the strongest fields observed in magnetic WDs. 
Our magnetic field scaling also exhibits a weak dependence on the rotation rate, $\Omega^{-1/6}$, arising from the dependence of convective compositional transport on rotation. The scaling therefore predicts stronger magnetic fields in more slowly rotating WDs. We note however that this trend is not supported by current observations, which show no systematic correlation between magnetic field strength and rotation period.

Applying these scaling laws to terrestrial planetary cores yields characteristic convective velocities of $10^{-5}-10^{-4}$ cm s$^{-1}$ for the Earth's core, for finger widths ranging from $30$ cm to $10$ m. These velocities are substantially smaller than estimates of core flow speeds ($\sim 0.1$ cm s$^{-1}$) \citep{Holme2006}. 
\addtext{At the finger size, this velocity implies local Reynolds number of unity and local Rossby number smaller than 0.1 even for stratification as strong as $N^2/\Omega^2=10^2$.}
The predicted internal magnetic field strengths in both the stratification-dominated and rotation-dominated regimes are significantly weaker than the observed geomagnetic field. If a fingering-convection dynamo operates within a stably stratified layer at the top of the Earth's core, we estimate that its contribution would account for at most $1\%$ of the geomagnetic field strength.
For Mercury, only the stratification-dominated regime satisfies the requirement that the magnetic Reynolds number exceeds the critical threshold. In this regime, we predict characteristic convective velocities of $10^{-5}$ cm s$^{-1}$ for finger widths of approximately $3$ m, sufficient to generate magnetic field strengths comparable with Mercury's surface field. A fingering-convection dynamo could therefore operate in Mercury's core, providing a potential mechanism for generating its unusually weak magnetic field. Although the dipolar magnetic fields generated in our simulations exhibit cyclic polarity reversals, such temporal variations are not characteristic of planetary magnetic fields. 
However, the origin of this cyclic behaviour may be related to the layer depth considered in our simulations, as the shell aspect ratio is known to influence the temporal properties of dynamo solutions \citep{Goudard2008,Silva2020}. Simulations of fingering convection in spherical shells spanning a range of layer depths will therefore be needed to determine whether the cyclic behaviour is a robust feature of the dynamo or a consequence of the shell geometry.

Finally, the extrapolation of our results to astrophysical objects should be interpreted with caution. For WDs, the gap between the magnetic Prandtl numbers accessible to our simulations and those expected in the crystallising core is relatively modest. In contrast, applying our scaling laws to terrestrial planetary cores requires extrapolation over many orders of magnitude in $\Pm$. Although the predicted magnetic-field scaling~\eqref{eq:Bscaling2} is independent of $\Pm$, we do not obtain self-sustained dynamos for $\Pm<1$. It is therefore uncertain whether this scaling remains valid in the low-$\Pm$ regime relevant to planetary cores. Addressing this question will require DNS at substantially higher Rayleigh numbers than are currently computationally feasible. Our exploration of parameter space is also limited by the large number of independent parameters governing the problem. In particular, we consider only a fixed density ratio, chosen near the middle of the range unstable to fingering convection. Simulations spanning the whole range, including cases close to both the onset boundary and neutrally-stable density gradient are needed to determine the sensitivity of the magnetic field strength and morphology on the density ratio. Future work should also extend the simulations to higher Lewis numbers and lower Ekman numbers towards stellar and planetary values to assess the robustness of our results.

\begin{acknowledgments}
This work was supported by the UK Science and Technology Facilities Council [ST/W001039/1; UKRI1201].
This research used the DiRAC Data Intensive service (CSD3) at the University of Cambridge, managed by the University of Cambridge University Information Services on behalf of the STFC DiRAC HPC Facility (\url{www.dirac.ac.uk}). The DiRAC component of CSD3 at Cambridge was funded by BEIS, UKRI and STFC capital funding and STFC operations grants. DiRAC is part of the UKRI Digital Research Infrastructure.
The authors also acknowledge the Rocket and Comet HPC facility at Newcastle University for providing computational resources that have contributed to the research results reported within this paper.
For the purpose of open access, the authors have applied a Creative Commons Attribution (CC BY) licence to any Author Accepted Manuscript version arising from this submission.
Datasets for this research are available on the Figshare powered Newcastle University research data repository 
(\url{https://data.ncl.ac.uk}) \citep{Guervilly2026data}. 
The numerical code (XSHELLS) used for this research is openly available at \url{https://nschaeff.bitbucket.io/xshells/}.
The authors thank the referee for suggestions that have improved the manuscript.
\end{acknowledgments}

\begin{contribution}
CG and GRS developed the initial research project and obtained the funding. 
CG performed the numerical simulations, carried out the analysis, and curates the data.
CG wrote the original draft. GRS edited the manuscript. 



\end{contribution}



\end{document}